# Tailoring Dislocations at the Atomic Scale by *in situ* Electron Beam Irradiation

Lin Yao[1]†, Han Yang[1]†, Mingwei Gao[2]†, Xuelin Yang[1,3,4]*, Yuanyuan Xue[5], Zhenghao Chen[1], Faquan Wu[1], Yingming Song[1], Beile Chen[1], Guangxu Ju[1,3], Fujun Xu[1,3], Ning Tang[1,3], Xinqiang Wang[1,3], Wei Chen[5], Bing Huang[2,7]*, Bo Shen[1,3,4,6]*

[1]State Key Laboratory of Artificial Microstructure and Mesoscopic Physics, Nano-optoelectronics Frontier Center of Ministry of Education, School of Physics, Peking University, Beijing 100871, P. R. China.

[2]Beijing Computational Science Research Center, Beijing 100193, P. R. China.

[3]Beijing Key Laboratory of Nitride Wide Bandgap Semiconductor Materials and Devices, School of Physics, Peking University, Beijing 100871, P. R. China.

[4]Peking University Yangtze Delta Institute of Optoelectronics, Nantong 226010, Jiangsu, P. R. China.

[5]National Key Laboratory of Intense Pulsed Irradiation Simulation and Effect, Northwest Institute of Nuclear Technology, Xi’an 710024, China.

[6]Collaborative Innovation Center of Quantum Matter, Beijing 100871, P. R. China.

[7]Department of Physics, Beijing Normal University, Beijing 100875, P. R. China.

*Corresponding author. Email: xlyang@pku.edu.cn (X.Y.), bing.huang@csrc.ac.cn (B.H.), bshen@pku.edu.cn (B.S.)

†These authors contributed equally to this work.

**Abstract:** Dislocation cores govern multiple properties of covalent crystals. However, configurations accessible from growth or deformation remain limited to near-equilibrium states, restricting the ability to multi-degree-of-freedom control. We introduce a targeted knock-on (TKO) strategy, delivering a focused electron beam to selected sites of a dislocation core, thereby switching among distinct configurations at will. Applied to mixed dislocations in gallium nitride, TKO enables bidirectional control of the dissociated state, expanding it from an equilibrium width of 1.8 nm to 6.6 nm and subsequently collapsing it into an undissociated core. Furthermore, steering the irradiation site yields kinked cores with various stacking sequences. Energetic modeling indicates that beam-induced vacancy supersaturation supplies the driving force for accessing these metastable configurations. This work provides a general route to atomic-scale defect engineering.

Crystalline materials owe many of their properties to the orderly arrangement of their atoms. Yet in practice, it is often the defects that break this order which determine how a material actually performs (*1–3*). Among these, dislocations, topological line defects, exert a profound influence on the mechanical, electronic, and optical behavior of functional materials (*2,4*). In covalent crystals, where strong directional bonding constrains core reconstruction, these configurations influence properties ranging from mechanical plasticity and carrier recombination to thermal transport (*5–8*). This limitation is particularly important in gallium nitride (GaN) and related III-nitrides, the materials underpinning solid-state lighting, power electronics and 5G radio-frequency devices. Here, dislocations can promote electrical leakage and nonradiative recombination, degrading the performance of electronic and photonic devices (*9–11*). Existing growth and processing routes provide access to only a limited set of core structures: configurations that are energetically unfavorable or kinetically inaccessible under processing conditions remain difficult to create and preserve. A method that could selectively create and retain such metastable configurations would turn the dislocation core from a fixed processing outcome into a structural degree of freedom for materials design.

The central challenge is to deliver energy locally enough to reconstruct a dislocation core without transforming the surrounding crystal. Conventional external stimuli such as mechanical stress (*12*), light (*13*) or electric fields (*14*) can drive dislocation motion, but they typically act on extended dislocation segments and cannot selectively address the atomic registry of an individual core, let alone drive it into a metastable configuration. Focused electron beams (FEB), in principle, offer the necessary precision (*15*). They have been used to remove or rearrange atoms in two-dimensional materials (*16–18*), drive the migration of planar defects (*19,20*) or induce local phase transformations (*21,22*) in bulk materials. But dislocations have resisted this control. They are spatially inhomogeneous, and their transformation demands the correlated displacement of specific atomic columns. Electron irradiation has so far been observed only to produce uncontrolled, stochastic motion (*23–25*), leaving a crucial capability unrealized: using a targeted beam not merely to move a dislocation, but to select the atomic configuration of its core. This raises a fundamental question: can we arbitrarily manipulate a dislocation core structure, switching it at will between distinct stable and metastable configurations?

Here, we establish a “targeted knock-on (TKO)” strategy to overcome this limitation, enabling the reversible, atomic-scale tailoring of dislocation core structures. This strategy relies on the precise delivery of a FEB to specific sites along a dislocation core, thereby inducing controlled, site-selective motion. We demonstrate this concept on the $1/3\langle 11\bar{2}3\rangle\{1\bar{1}00\}$ mixed-type dislocation in GaN, a system known to dissociate into a stacking fault (SF) ribbon bounded by two partial dislocations (PDs) (*26–29*). Using TKO, we achieve bidirectional control of the SF width: expanding it significantly beyond its thermal equilibrium separation or collapsing it entirely into an undissociated state. Furthermore, by precisely selecting the irradiation site, we can steer the climb of individual PDs along multiple directions, generating kinked SF configurations with tailored atomic structures. By combining an analytical model based on anisotropic elasticity, we elucidate the energetic evolution of the irradiation-driven core transformation and demonstrate that the TKO strategy can access a broad spectrum of metastable core configurations far beyond the equilibrium state. This work establishes a generalizable framework for defect engineering, paving the way toward the atomic-scale fabrication of next-generation functional materials and devices.

## Proposal of the TKO strategy

Once the Burgers vector is determined, the core structure of a dislocation is defined by its relaxation behavior on the available glide planes. Achieving precise control over the core therefore requires the ability to switch the dislocation between distinct sets of glide planes, a process intrinsically linked to dislocation climb. Since climb is mediated by point defects, we introduce a FEB as a controlled source of such defects (Fig. 1A). The FEB offers two principal advantages: first, by confining irradiation to specific atomic sites at room temperature, it prevents the long-range migration of point defects, which is otherwise difficult to restrain in strongly covalent materials; second, it minimizes the generation of extraneous point-defect damage. We term this regulatory approach “targeted knock-on (TKO)”.

To demonstrate the capabilities of the TKO strategy, we applied it to manipulate the $1/3\langle 11\overline{2}3\rangle\{1\overline{1}00\}$ mixed-type dislocations in GaN. This class of dislocation has been shown to undergo a climb-induced dissociation, producing a structure comprising a 5-atom-ring PD, a 7-atom-ring PD, and an intervening SF ribbon characterized by alternating 4/8-atom-rings (Fig. 1B). The dissociation reaction has been established as $1/3[11\overline{2}3] \rightarrow 1/6[11\overline{2}3] + \mathrm{SF}_{1/2[1\overline{1}01]} + 1/6[11\overline{2}3]$ (*27*) (for a detailed description of this dislocation type, see supplementary text session 1 and fig. S1). We demonstrate precise, bidirectional control over this dissociation process (Fig. 1C): irradiation at one partial core expands the SF ribbon far beyond its equilibrium width, whereas targeting the other shrinks it into an undissociated state. Beyond this width control, specific site-selective irradiation also yields a family of deformed core configurations far from equilibrium, including kinked SF geometries (Fig. 1D). Because all these structures are formed through climb, the climbed dislocations become firmly pinned once the irradiation-induced defects are consumed, thereby preserving the metastable configuration. All manipulations are performed within a scanning transmission electron microscope (STEM), enabling *in situ* tracking at atomic resolution (movies S1–S6).

## Atomic-scale reversible control of dislocation dissociated states

We now present the detailed results of dislocation manipulation in GaN. The GaN samples were epitaxially grown on a silicon substrate and therefore possess a high dislocation density ($\sim 10^{8}$ $\mathrm{cm}^{-2}$), which facilitates the localization of individual dislocations (for further details, see supplementary text session 2, figs. S2–S4, and table S1). The irradiation area of FEB was measured to have a diameter of 0.79 ± 0.13 nm, determined mainly by broadening effect (supplementary text session 3 and fig. S5). In all experiments, the accelerating voltage was set to 300 kV and the beam current to 40 pA, corresponding to a dose rate of $\sim 10^{9}\ \mathrm{e}^{-}\ \mathrm{nm}^{-2}\ \mathrm{s}^{-1}$ (see Materials and Methods for other TEM parameters).

To promote dissociation, we selected a dissociated mixed-type dislocation with an initial SF width of ~1.8 nm, a configuration commonly observed in GaN (*27,30*) (Fig. 2A). By continuously irradiating the leading 5-atom-ring PD for 30 s per step, this partial climbs in the $[\overline{1}100]$ direction while the trailing 7-atom-ring partial remains stationary, resulting in a progressive increase of the width (Figs. 2B, C and movie S1). Frame-by-frame STEM imaging reveals that the 5-atom-ring partial climbs via a periodic “5-/9-atom-ring” alternating transformation (Fig. 2G), consistent with the climb behavior documented during epitaxial growth (*27*) (see supplementary text session 4 and fig. S6 for details). Although FEB covered the entire 5-/9-atom-ring PD, ultimately only the top atomic column was completely displaced, while the other atomic columns gradually returned to their original positions (fig. S7). SF widths exceeding ~2 nm lie far from thermal equilibrium and have never been observed in as-grown GaN (*26–30*). After the beam was switched off, the expanded core configuration showed no measurable change in SF width over 10 min (fig. S8), indicating that it is metastable rather than beam-stabilized. Minor displacements during irradiation may produce a transient “step” structure along the extended dislocation (refer to the arrow in Fig. 2C); however, such features dissolve during subsequent atomic shuffling (see supplementary text session 5 and figs. S9, S10). We quantified the relationship between the SF width and total irradiation time, which can be divided into two stages (Fig. 2I): an initial linear stage, during which each irradiation step widens the SF by ~0.7 nm, followed by a saturation stage, in which the width reaches an upper limit of ~6.6 nm and further irradiation produces no additional expansion.

Conversely, to prevent dissociation, we began with the same dislocation in its fully expanded state (width ~6.6 nm, Fig. 2C). By continuously irradiating the trailing 7-atom-ring PD for 30 s per step, this PD also climbs in the $[\bar{1}100]$ direction while the leading PD remains stationary, thereby reducing the SF width (Figs. 2D–F and movie S2) and ultimately collapsing the defect into a non-dissociated state (5/7-atom-ring structure, fig. S1C). The 7-atom-ring PD climbs via a “7-/7’-atom-ring” alternating transformation (Fig. 2H), a mode that differs from the climb behavior observed during epitaxial growth (*31*) (see supplementary text session 4 and fig. S11). Notably, we observe that the 5-atom-ring PD also undergoes a certain degree of climb during this process (Figs. 2E and F), which we attribute to excess interstitial atoms generated at the irradiated 7-atom-ring site promoting the negative climb of the 5-atom-ring core. The contraction kinetics also exhibit two distinct regimes (Fig. 2I); the nonlinear regime arises because, when the SF width falls below ~0.6 nm, the irradiated area partially overlaps with the 5-atom-ring core. Based on the above results, our TKO strategy has demonstrated a remarkable ability to precisely control the structure of dislocation cores.

## Multi-orientation control of dislocation climb

Beyond the primary climb direction that is energetically favored, the TKO strategy also enables control over multiple alternative climb orientations. Taking the 5-atom-ring PD as an example, we find that irradiating a side (S) site rather than the top (T) site of the core drives the PD to climb along the $[\bar{2}110]$ direction (Fig. 3A), simultaneously introducing a kink in the attached SF ribbon. Under sustained irradiation, a series of distinct climb trajectories and corresponding kinked SF configurations are realized (Fig. 3B). Atomic-resolution imaging reveals that these kinked segments adopt symmetric 4/4-atom-ring or 8/8-atom-ring stacking sequences, in striking contrast to the alternating 4/8-atom-ring structure of the straight SF. This multi-orientation response arises from a competition between the $[\bar{2}110]$ climb of the 5-atom-ring PD and the relaxation of the SF ribbon toward the $[\bar{1}100]$ direction. The representative core structures, spanning a range of effective climb directions, are displayed in Figs. 3C–E; the measured angles relative to the $[\bar{1}100]$ direction are 12.5° (C), 20.8° (D) and 14.8° (E), respectively. Other structures are listed in Fig. 1D (14.9°) and fig. S12. The ability to steer dislocation climb along non-canonical paths and to engineer kinked SF geometries substantially expands the design space for tailoring dislocation-related properties.

## Mechanisms for dislocation core control

To understand how a FEB can so effectively manipulate the dislocation core, we need to consider the underlying energetics. When the electron beam focuses on the dislocation core, excess point defects are temporarily introduced to the core (Fig. 4A), thereby altering the thermodynamic driving forces that govern its structure. As the electron beam interacts directly with the atoms in the dislocation core, the point defects confined to the dislocation core region are primarily Ga vacancies and N vacancies. Interstitial atoms are expected to remain within the surrounding lattice or leave the film, and to disappear almost entirely during the subsequent dynamic recovery process (fig. S7). We next describe this effect by combining a simplified energetics model rooted in anisotropic elasticity with computational simulations.

The change in energy between an irradiated, dissociated dislocation and a non-dissociated dislocation is the sum of the equilibrium (*2,30*) and non-equilibrium (*2*) terms, which is expressed as (For details, refer to supplementary text session 6 and fig. S13)

$$\Delta E = \gamma r - \frac{K_{\mathrm{e}} b_{\mathrm{e}}^{2}}{2\pi} \ln \frac{r}{r_{\mathrm{oe}}} - \frac{K_{\mathrm{s}} b_{\mathrm{s}}^{2}}{2\pi} \ln \frac{r}{r_{\mathrm{os}}} + \Delta E_{\mathrm{c}} + CAk_{\mathrm{B}}T \ln \frac{C}{C_0}$$

The first four of these are used as the equilibrium energy of the dislocation, where $\gamma$, the SF energy obtained from density functional theory calculations (supplementary text session 7, fig. S9 and table S2); $K_{\mathrm{e}} = 172$ GPa and $K_{\mathrm{s}} = 101$ GPa, the elastic constants (supplementary text session 6); $b_{\mathrm{e}} = a/2 = 0.159$ nm and $b_{\mathrm{s}} = c/2 = 0.259$ nm, the edge and screw components of the Burgers vector, respectively (table S1); $r_{\mathrm{oe}} \approx b_{\mathrm{e}}$ and $r_{\mathrm{os}} \approx b_{\mathrm{s}}$, core radii, respectively; $\Delta E_{\mathrm{c}}$, difference in core energy between the dissociated and undissociated configurations, remaining approximately constant. The last term is the non-equilibrium chemical potential supplied by the supersaturated vacancies introduced by the electron beam, where $C$, the concentration of irradiation-induced vacancies; $C_0$, the equilibrium vacancy concentration at the dislocation core; $A$, the area illuminated by the focused beam; $k_{\mathrm{B}}$, the Boltzmann constant; $T$, the temperature. When $C \gg C_0$, this term becomes strongly positive, providing the energy reservoir that can push the dislocation away from its equilibrium separation.

Firstly, the equilibrium (initial) state is considered. Figure 4B displays the energy profiles in the absence of the core-energy difference (near constant) and the irradiation-specific driving force. Two values were selected for the SF energy: $5.89\ \mathrm{eV \cdot nm^{-2}}$, obtained from density functional theory (DFT) calculations on periodic supercells, and $5.72\ \mathrm{eV \cdot nm^{-2}}$, estimated from the DFT energy-area slope for supercell-cluster models (see supplementary text session 7, figs. S9, S14, and S15). Both curves reach a minimum at ~1.7 nm, which is close to the initial SF width observed experimentally. Configurations with widths exceeding this equilibrium value are inherently metastable: they reside in local energy valleys that would remain inaccessible without the continuous injection of vacancies. To evolve from one metastable width to the next, the system must overcome a climb barrier. The excess chemical energy supplied by the supersaturated vacancies provides the thermodynamic driving force for this process. Each elementary climb step consumes a portion of the vacancy supersaturation, after which the local vacancy concentration largely relaxes (as assumed in our simplified model; see fig. S7). By equating the vacancy-supplied energy to the barrier height for a single climb step ($\Delta r = 2a/\sqrt{3} \approx 0.368\ \mathrm{nm}$), we can derive the relationship between maximum SF width and the critical vacancy concentration:

$$r_{\mathrm{max}} = \frac{\Delta r}{\exp\left[\frac{2\pi\gamma\Delta r - 2\pi C A k_{\mathrm{B}} T \ln(C/C_0)}{K_{\mathrm{e}} b_{\mathrm{e}}^2 + K_{\mathrm{s}} b_{\mathrm{s}}^2}\right] - 1}$$

The relationship is shown in Fig. 4C. To directly compare these predictions with experiment, we varied the duration of each irradiation step and recorded the corresponding maximum dissociation width (see figs. S16, S17 and movies S3–S6). The maximum width reaches ~3.8 nm for 10 s step irradiation and ~4.2 nm for 20 s (Fig. 4C). To convert step irradiation time $t$ into an absolute vacancy concentration, we use a first-order kinetic relation based on nucleation-annihilation considerations: $C = \eta\Phi\tau\left(1 - \mathrm{e}^{-t/\tau}\right)$, where $\eta$, production rate of vacancies; $\Phi = 4.97 \times 10^{22}\ \mathrm{e \cdot nm^{-2} \cdot s^{-1}}$, flux rate; $\tau$, timescale of dynamic recovery. If there is a good match between the converted vacancy concentration and the maximum SF width (Fig. 4C), the fit should yield $\eta \approx 0.026\ \mathrm{cm^{-1}}$ and $\tau \approx 7.5\ \mathrm{s}$. The former shows good agreement with previous experimental results on the production rate of N-vacancies (*32,33*) (given that the production rate of Ga-vacancy is far less than N-vacancy, see discussion), while the latter reflects the dynamic recovery capability of GaN point defects under electron excitation. In the case of kinked SFs, quantitative energetic analysis remains challenging due to the greater structural complexity of these configurations. Qualitatively, however, kinked SFs are expected to possess higher formation energies, and the critical vacancy concentrations required to stabilize them are anticipated to be correspondingly elevated.

## Discussion and generalizability

As Ga and N vacancies are the main point defects that provides the driving force in the TKO strategy, it is necessary to understand how Ga and N atoms are displaced by a 300 keV FEB. Whereas prior work establishes that 300 keV irradiation readily displaces N yet leaves Ga atoms largely unperturbed (*33,34*) (see also supplementary text session 8 and fig. S18), the dislocation climb observed here implicates Ga displacement, a clear departure from conventional knock-on predictions (*16*). Because semiconductor materials exhibit a relatively short characteristic time for momentum transfer, knock-on and radiolysis can proceed cooperatively within the same irradiation event (*35*). In the radiolytic pathway, inelastic scattering excites valence electrons, rupturing chemical bonds and transiently weakening the local lattice. The high dose rate delivered by the focused beam ensures that knock-on events may occur concurrently, at which point the effective displacement threshold for Ga is substantially reduced. Consistent with this picture, prolonged irradiation with a parallel beam and large-area scanning irradiation, as previously reported (*29,36*), induces extremely limited change over a longer timescale, confirming that the high local current density of the focused beam is essential. Alternative mechanisms, including beam-induced heating and surface sputtering, are ruled out by quantitative analysis (supplementary text sessions 9 and 10). We also note that the recombination enhanced defects reaction (REDR) mechanism (*24,25*) transfers only a limited amount of energy, making it difficult to obtain metastable core configurations.

The TKO strategy holds broad implications beyond the GaN system demonstrated here. In elemental semiconductors, for instance, the mechanical response is governed by the subtle distinction between the shuffle and glide sets of the dislocation core, two configurations that differ only in the atomic registry along the line direction yet exhibit significantly different mobilities (*2,37*). Because these core variants interconvert via climb (*38*), they are directly addressable by the site-selective irradiation afforded by TKO. In compound semiconductors, the technique offers an additional degree of freedom: the polarity of the dislocation core (defined by the terminating atomic species (*39*)) can be locally inverted through controlled climb, thereby modifying the local electronic density of states. More broadly, such atomic-scale command over extended defect cores provides a new lever for tuning functional responses in ferroelectrics (*12*) and in thermoelectrics (*40*). Finally, the requirement of electron-transparent specimens is not fundamental; integration of a focused electron source into scanning probe platforms offers a viable pathway toward implementing TKO-based defect engineering in bulk or device-scale environments.

In conclusion, we have demonstrated precise, atomic-scale control over dislocation core structures through the site-selective delivery of a FEB. Irradiation at the 5-atom-ring PD core drives dissociation of the SF ribbon, expanding it well beyond thermal equilibrium; conversely, targeting the 7-atom-ring core suppresses dissociation, shrinking the ribbon into an undissociated state. Beyond this bidirectional regulation, we have shown that the climb pathway can be redirected along multiple orientations by irradiating specific side sites, enabling the formation of kinked core configurations. By combining an analytical model based on anisotropic elasticity with DFT calculations and MD simulations, we elucidate the energetic landscape of this irradiation-driven process and show that the TKO strategy can access a broad spectrum of metastable core configurations far from equilibrium. The TKO strategy thus provides a generalizable and minimally invasive route for dislocation-based defect engineering and atomic-scale fabrication across functional materials and devices.

## References and Notes

1. A. M. Stoneham, *Theory of Defects in Solids: Electronic Structure of Defects in Insulators and Semiconductors* (Oxford Univ. Press, London, United Kingdom, 1975).
2. P. M. Anderson, J. P. Hirth, J. Lothe, *Theory of Dislocations*, 3rd Edition (Cambridge Univ. Press, New York, 2017).
3. A. P. Sutton, R. W. Balluffi, *Interfaces in Crystalline Materials* (Oxford Univ. Press, London, 1995).
4. M. Kleman, J. Friedel, Disclinations, dislocations, and continuous defects: A reappraisal, *Rev. Mod. Phys.* **80**, 61–115 (2008).
5. C. Li, Y. Wu, T. J. Pennycook, A. R. Lupini, D. N. Leonard, W. Yin, N. Paudel, M. Al-Jassim, Y. Yan, S. J. Pennycook, Carrier separation at dislocation pairs in CdTe, *Phys. Rev. Lett.* **111**, 096403 (2013).
6. Y. Ni, S. Xiong, S. Volz, T. Dumitricǎ, Thermal transport along the dislocation line in silicon carbide, *Phys. Rev. Lett.* **113**, 124301 (2014).
7. N. Shibata, M. F. Chisholm, A. Nakamura, S. J. Pennycook, T. Yamamoto, Y. Ikuhara, Nonstoichiometric dislocation cores in α-alumina, *Science* **316**, 82–85 (2007).
8. A. H. Heuer, C. L. Jia, K. P. D. Lagerlöf, The core structure of basal dislocations in deformed sapphire ($\alpha$-$Al_2O_3$), *Science* **330**, 1227–1231 (2010).

9. C. Tu, C. Hung, K. Hong, S. Elangovan, W. Yu, Y. Hsiao, W. Lin, R. Kumar, Z. Huang, Y. Hong, Y. Hsiao, R. Horng, B. Tsui, T. Wu, J. He, H. Kuo, Industry perspective on power electronics for electric vehicles, *Nat. Rev. Electr. Eng.* **1**, 435–452 (2024).

10. T. Narita, T. Kachi, *Characterization of Defects and Deep Levels for GaN Power Devices* (AIP Publishing, Melville, 2020).

11. Y. Yao, S. Huang, R. Cao, Z. Zhang, X. Wang, Q. Jiang, J. Shi, C. Zhang, J. Liu, K. Wei, Y. Pei, H. Zhang, H. Qian, F. Guo, G. Li, N. Tang, J. Luo, W. Ge, X. Liu, B. Shen, K. J. Chen, Dislocation-assisted electron and hole transport in GaN epitaxial layers, *Nat. Commun.* **16**, 6448 (2025).

12. M. Höfling, X. Zhou, L. M. Riemer, E. Bruder, B. Liu, L. Zhou, P. B. Groszewicz, F. Zhuo, B. Xu, K. Durst, X. Tan, D. Damjanovic, J. Koruza, J. Rödel, Control of polarization in bulk ferroelectrics by mechanical dislocation imprint, *Science* **372**, 961–964 (2021).

13. Y. Oshima, A. Nakamura, K. Matsunaga, Extraordinary plasticity of an inorganic semiconductor in darkness, *Science* **360**, 772–774 (2018).

14. M. Li, Y. Shen, K. Luo, Q. An, P. Gao, P. Xiao, Y. Zou, Harnessing dislocation motion using an electric field, *Nat. Mater.* **22**, 958–963 (2023).

15. O. Dyck, M. Ziatdinov, D. B. Lingerfelt, R. R. Unocic, B. M. Hudak, A. R. Lupini, S. Jesse, S. V. Kalinin, Atom-by-atom fabrication with electron beams, *Nat. Rev. Mater.* **4**, 497–507 (2019).

16. T. Susi, J. C. Meyer, J. Kotakoski, Quantifying transmission electron microscopy irradiation effects using two-dimensional materials, *Nat. Rev. Phys.* **1**, 397–405 (2019).

17. H. Duan, X. Wang, T. Zheng, Y. Song, K. Du, Unique structures and properties of low-dimensional metallic materials fabricated by electron beam etching, *Adv. Funct. Mater.* **35**, 2412694 (2025).

18. X. Han, M. Niu, Y. Luo, R. Li, J. Dan, Y. Hong, X. Wu, A. V. Trukhanov, W. Ji, Y. Wang, J. Zhou, J. Qiao, J. Zhang, X. Zhao, Atomically engineering metal vacancies in monolayer transition metal dichalcogenides, *Nat. Synth.* **3**, 586–594 (2024).

19. K. Tong, X. Zhang, Z. Li, Y. Wang, K. Luo, C. Li, T. Jin, Y. Chang, S. Zhao, Y. Wu, Y. Gao, B. Li, G. Gao, Z. Zhao, L. Wang, A. Nie, D. Yu, Z. Liu, A. V. Soldatov, W. Hu, B. Xu, Y. Tian, Structural transition and migration of incoherent twin boundary in diamond, *Nature* **626**, 79–85 (2024).

20. J. Wei, B. Feng, R. Ishikawa, T. Yokoi, K. Matsunaga, N. Shibata, Y. Ikuhara, Direct imaging of atomistic grain boundary migration, *Nat. Mater.* **20**, 951–955 (2021).

21. T. Shi, Y. Li, Y. Zhu, Y. Wang, W. Geng, J. Liu, J. Wang, H. Zhu, Y. Tang, X. Ma, *In-situ* observation of atom motion and manipulation of structural transformation, *Adv. Mater.* **38**, e20290 (2025).

22. W. Geng, B. Wang, Y. Zhu, S. Zhang, M. Liao, X. Ma, Roadmap of phase transitions in hafnia-based superlattice films, *Nat. Commun.* **17**, 4676 (2026).

23. D. Cherns, G. Feuillet, The mechanism of dislocation climb in GaAs under electron irradiation, *Philos. Mag. A* **51**, 661–674 (1985).

24. Y. Ohno, I. Yonenaga, K. Miyao, K. Maeda, H. Tsuchida, *In-situ* transmission electron microscopy of partial-dislocation glide in 4H-SiC under electron radiation, *Appl. Phys. Lett.* **101**, 042102 (2012).

25. I. Belabbas, I. G. Vasileiadis, J. Moneta, J. Smalc-Koziorowska, G. P. Dimitrakopulos, Recombination of Shockley partial dislocations by electron beam irradiation in wurtzite GaN, *J. Appl. Phys.* **126**, 165702 (2019).

26. I. Arslan, A. Bleloch, E. A. Stach, N. D. Browning, Atomic and electronic structure of mixed and partial dislocations in GaN, *Phys. Rev. Lett.* **94**, 025504 (2005).

27. H. Yang, J. G. Lozano, T. J. Pennycook, L. Jones, P. B. Hirsch, P. D. Nellist, Imaging screw dislocations at atomic resolution by aberration-corrected electron optical sectioning, *Nat. Commun.* **6**, 7266 (2015).

28. H. Yang, X. Han, X. Yang, Y. Song, B. Chen, Z. Chen, G. Ju, F. Xu, N. Tang, T. Yu, X. Wang, W. Ge, B. Huang, B. Shen, Atomistic understanding of dislocation climb in nitride semiconductors: Role of asymmetric jogs, *Phys. Rev. Lett.* **134**, 056102 (2025).

29. Z. Li, W. Zhang, J. Chen, L. Wang, X. Su, K. Xu, Fermi-level reduction drives vacancy-mediated dislocation motion, *Phys. Rev. Lett.* **137**, 106101 (2026).

30. P. B. Hirsch, J. G. Lozano, S. Rhode, M. K. Horton, M. A. Moram, S. Zhang, M. J. Kappers, C. J. Humphreys, A. Yasuhara, E. Okunishi, P. D. Nellist, The dissociation of the $[a + c]$ dislocation in GaN, *Philos. Mag.* **93**, 3925–3938 (2013).

31. H. Yang, X. Han, X. Yang, K. Zhang, Y. Xue, Y. Song, B. Chen, L. Yao, Y. Wang, G. Ju, F. Xu, N. Tang, T. Yu, X. Wang, W. Ge, B. Huang, B. Shen, Core-symmetry-governed anomalous dislocation dynamics (unpublished).

32. D. C. Look, G. C. Farlow, P. J. Drevinsky, D. F. Bliss, J. R. Sizelove, On the nitrogen vacancy in GaN, *Appl. Phys. Lett.* **83**, 3525–3527 (2021).

33. M. Horita, T. Narita, T. Kachi, J. Suda, Nitrogen-displacement-related electron traps in n-type GaN grown on a GaN freestanding substrate, *Appl. Phys. Lett.* **118**, 012106 (2021).

34. A. S. Hauck, M. Jin, B. R. Tuttle, Atomic displacement threshold energies and defect generation in GaN, AlN, and AlGaN: A high-throughput molecular dynamics investigation, *Appl. Phys. Lett.* **124**, 152107 (2024).

35. N. Jiang, Electron beam damage in oxides: A review, *Rep. Prog. Phys.* 79, 016501 (2016).

36. S. L. Rhode, M. K. Horton, W. Y. Fu, S.-L. Sahonta, M. J. Kappers, T. J. Pennycook, C. J. Humphreys, R. O. Dusane, M. A. Moram, Dislocation core structures in Si-doped GaN, *Appl. Phys. Lett.* **107**, 243104 (2015).

37. L. Pizzagalli, P. Beauchamp, Dislocation motion in silicon: The shuffle-glide controversy revisited, *Philos. Mag. Lett.* **88**, 421–427 (2008).

38. J. F. Justo, M. de Koning, W. Cai, V. V. Bulatov, Vacancy interaction with dislocations in silicon: The shuffle-glide competition, *Phys. Rev. Lett.* **84**, 2172–2175 (2000).

39. S. Öberg, P. K. Sitch, R. Jones, M. I. Heggie, First-principles calculations of the energy barrier to dislocation motion in Si and GaAs, *Phys. Rev. B* **51**, 13138–13145 (1995).

40. P. Zhao, W. Xue, Y. Zhang, S. Zhi, X. Ma, J. Qiu, T. Zhang, S. Ye, H. Mu, J. Cheng, X. Wang, S. Hou, L. Zhao, G. Xie, F. Cao, X. Liu, J. Mao, Y. Fu, Y. Wang, Q. Zhang, Plasticity in single-crystalline $Mg_3Bi_2$ thermoelectric material, *Nature* **631**, 777–782 (2024).

41. G. Kresse, J. Furthmüller, Efficient iterative schemes for ab initio total-energy calculations using a plane-wave basis set, *Phys. Rev. B* **54**, 11169–11186 (1996).

42. J. P. Perdew, K. Burke, M. Ernzerhof, Generalized gradient approximation made simple, *Phys. Rev. Lett.* **77**, 3865–3868 (1996).

43. G. Kresse, D. Joubert, From ultrasoft pseudopotentials to the projector augmented-wave method, *Phys. Rev. B* **59**, 1758–1775 (1999).

44. P. Hirel, Atomsk: A tool for manipulating and converting atomic data files, *Comput. Phys. Commun.* **197**, 212–219 (2015).

45. A. P. Thompson, H. M. Aktulga, R. Berger, D. S. Bolintineanu, W. M. Brown, P. S. Crozier, P. J. in 't Veld, A. Kohlmeyer, S. G. Moore, T. D. Nguyen, R. Shan, M. J. Stevens, J. Tranchida, C. Trott, S. J. Plimpton, LAMMPS—a flexible simulation tool for particle-based materials modeling at the atomic, meso, and continuum scales, *Comput. Phys. Commun.* **271**, 108171 (2022).

46. A. Béré, A. Serra, On the atomic structures, mobility and interactions of extended defects in GaN: Dislocations, tilt and twin boundaries, *Philos. Mag.* **86**, 2159–2192 (2006).

47. H. Morkoç, *Handbook of Nitride Semiconductors and Devices, Vol. 1: Materials Properties, Physics and Growth* (Wiley-VCH, New York, 2008).

48. I. Belabbas, A. Béré, J. Chen, S. Petit, M. Akli Belkhir, P. Ruterana, G. Nouet, Atomistic modeling of the ($a$+$c$)-mixed dislocation core in wurtzite GaN, *Phys. Rev. B* **75**, 115201 (2007).

49. I. Belabbas, J. Chen, G. Nouet, Electronic structure and metallization effects at threading dislocation cores in GaN, *Comput. Mater. Sci.* **90**, 71–81 (2014).

50. H. Xiong, J. Wu, Z. Fang, Atomic-scale studies of ($a$+$c$)-type dislocation dissociation in wurtzite GaN, *Appl. Phys. Express* **11**, 025502 (2018).

51. S. Fan, R. Liu, Y. Huang, J. Liu, X. Zhan, X. Sun, M. Feng, Y. Yin, Q. Sun, H. Yang, Observation of threading dislocations and misfit dislocation half-loops in GaN/AlGaN heterostructures grown on Si using electron channeling contrast imaging, *J. Appl. Phys.* **132**, 105302 (2022).

52. M. A. Moram, C. S. Ghedia, D. V. S. Rao, J. S. Barnard, Y. Zhang, M. J. Kappers, C. J. Humphreys, On the origin of threading dislocations in GaN films, *J. Appl. Phys.* **106**, 073513 (2009).

53. D. B. Williams, C. B. Carter, *Transmission Electron Microscopy: A Textbook for Materials Science* (Springer, New York, 2009).

54. J. Ghatak, A. Chatterjee, S. M. Shivaprasad, Site-specific angular dependent determination of inelastic mean free path of 300 keV electrons in GaN nanorods, *J. Microsc.* **282**, 250–257 (2021).

55. E. Müller, M. Hugenschmidt, D. Gerthsen, Electron-beam broadening in electron microscopy by solving the electron transport equation, *Phys. Rev. Res.* **2**, 043313 (2020).

56. C. M. Drum, Intersecting faults on basal and prismatic planes in aluminium nitride, *Philos. Mag.* **11**, 313–334 (1965).

57. J. E. Northrup, Theory of the $(1\underline{2}10)$ prismatic stacking fault in GaN, *Appl. Phys. Lett.* **72**, 2316–2318 (1998).

58. K. Shiraishi, A new slab model approach for electronic structure calculation of polar semiconductor surface, *J. Phys. Soc. Jpn.* **59**, 3455–3458 (1990).

59. R. F. Egerton, P. Li, M. Malac, Radiation damage in the TEM and SEM, *Micron* **35**, 399–409 (2004)

60. J. Nord, K. Nordlund, J. Keinonen, Molecular dynamics study of damage accumulation in GaN during ion beam irradiation, *Phys. Rev. B* **68**, 184104 (2003).

61. H. Y. Xiao, F. Gao, X. T. Zu, W. J. Weber, Threshold displacement energy in GaN: Ab initio molecular dynamics study, *J. Appl. Phys.* **105**, 123527 (2009).

62. V. Leitgeb, L. Mitterhuber, B. Kosednar-Legenstein, E. Bahat-Treidel, F. Brunner, E. Kraker, Thermal properties of GaN layers on foreign vs native substrates: Enabling cost-effective solutions for vertical GaN-based transistors, *J. Appl. Phys.* **138**, 075104 (2025).

63. W. A. McKinley, H. Feshbach, The Coulomb scattering of relativistic electrons by nuclei, *Phys. Rev.* **74**, 1759 (1948).

64. R. F. Egerton, R. McLeod, F. Wang, M. Malac, Basic questions related to electron-induced sputtering in the TEM, *Ultramicroscopy* **110**, 991–997 (2010).

65. Y. Takagi, M. Ahart, T. Azuhata, T. Sota, K. Suzuki, S. Nakamura, Brillouin scattering study in the GaN epitaxial layer, *Physica B* **219–220**, 547–549 (1996).

66. J. Elsner, M. Kaukonen, M. I. Heggie, M. Haugk, Th. Frauenheim, R. Jones, Domain boundaries on $\{11\overline{2}0\}$ planes in GaN: A theoretical study, *Phys. Rev. B* **58**, 15347–15350 (1998).

67. J. E. Northrup, Shallow electronic states induced by prismatic stacking faults in AlN and GaN, *Appl. Phys. Lett.* **86**, 071901 (2005).

**Acknowledgments:** The authors acknowledge Electron Microscopy Laboratory of Peking University, China, for the use of ThermoFisher Helios G4 UX and FEI Titan Cubed Themis G2 300 TEM.

**Funding:** This work was supported by

National Science and Technology Major Project (Grant 2024ZD0604700)

National Natural Science Foundation of China (Grants 62525403, 62234002, 62334012, 62534001, and W2511008)

Postdoctoral Fellowship Program and China Postdoctoral Science Foundation (Grant BX2026194)

**Author contributions:**

Conceptualization: HY, XY, BH, BS

Methodology: LY, HY, MG

Investigation: LY, HY, MG

Visualization: LY, HY, MG, YX, ZC, FW, YS, BC

Funding acquisition: HY, XY, BH, BS

Project administration: XY, BH, BS

Supervision: XY, GJ, FX, NT, XW, WC, BH, BS

Writing – original draft: LY, HY, MG

Writing – review & editing: XY, BH, BS

**Competing interests:** The authors declare that they have no competing interests.

**Data, code, and materials availability:** All data are available in the main text or the supplementary materials.

## Supplementary Materials

Materials and Methods

Supplementary Text

Figs. S1 to S18

Tables S1 to S2

References (*1–31*)

Movies S1 to S6

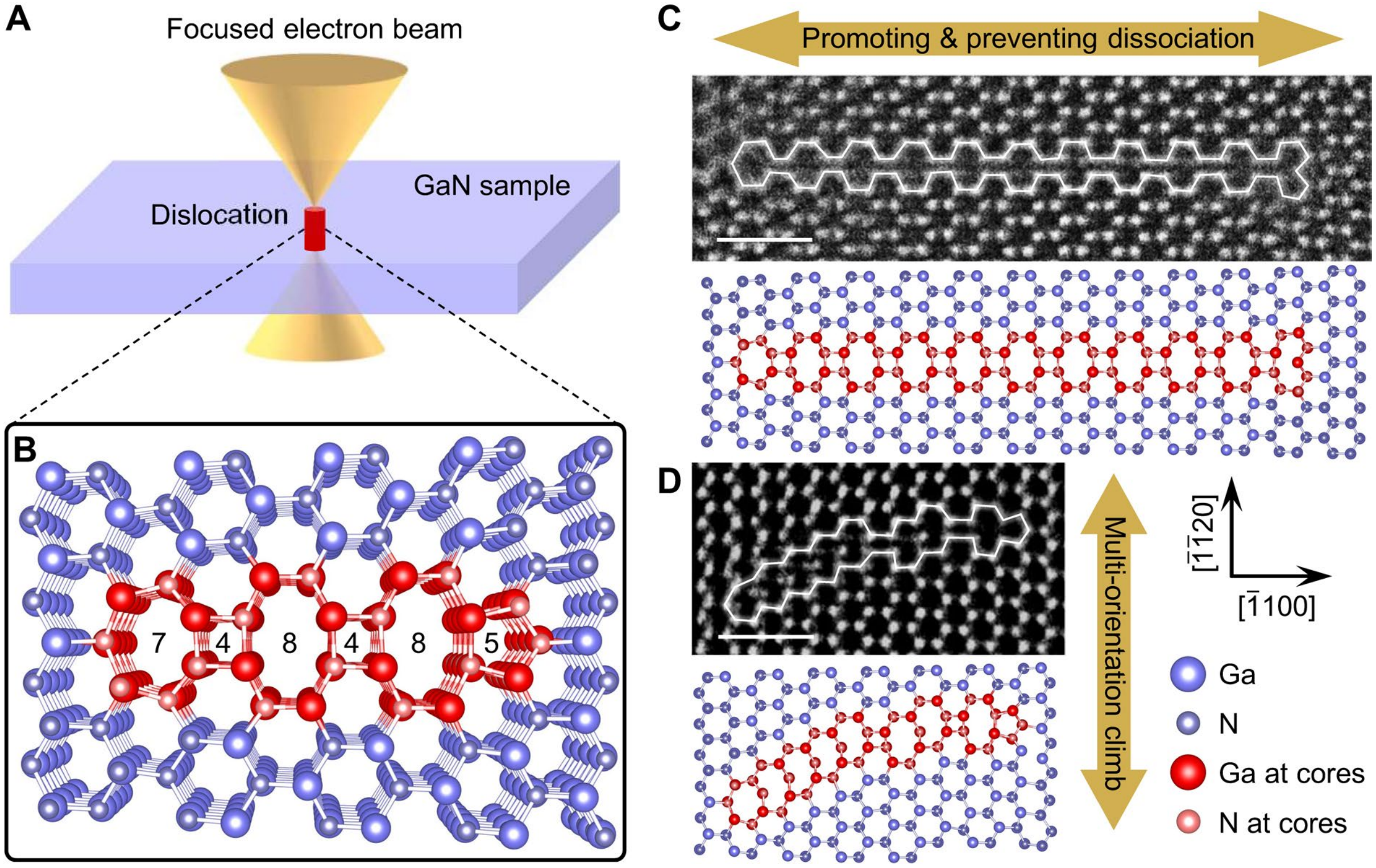

**Fig. 1. Experimental set-up and preview of the targeted knock-on strategy.** (**A**) Schematic diagram of the experimental set-up of the TKO strategy. A FEB is precisely controlled on the core structure of a dislocation in GaN. (**B**) The dissociated $1/3\langle 11\bar{2}3\rangle\{1\bar{1}00\}$ mixed-type dislocation consists of a 7-atom-ring PD, a 5-atom-ring PD and a periodic 4/8-atom-ring SF ribbon. (**C**) By irradiating two different PDs, it is possible to either promote or prevent dissociation. (**D**) By fine-tuning the irradiation sites, it is possible to achieve multi-orientation climb of PDs and obtain core structures with various deformations. Scale bars in (C) and (D): 1 nm.

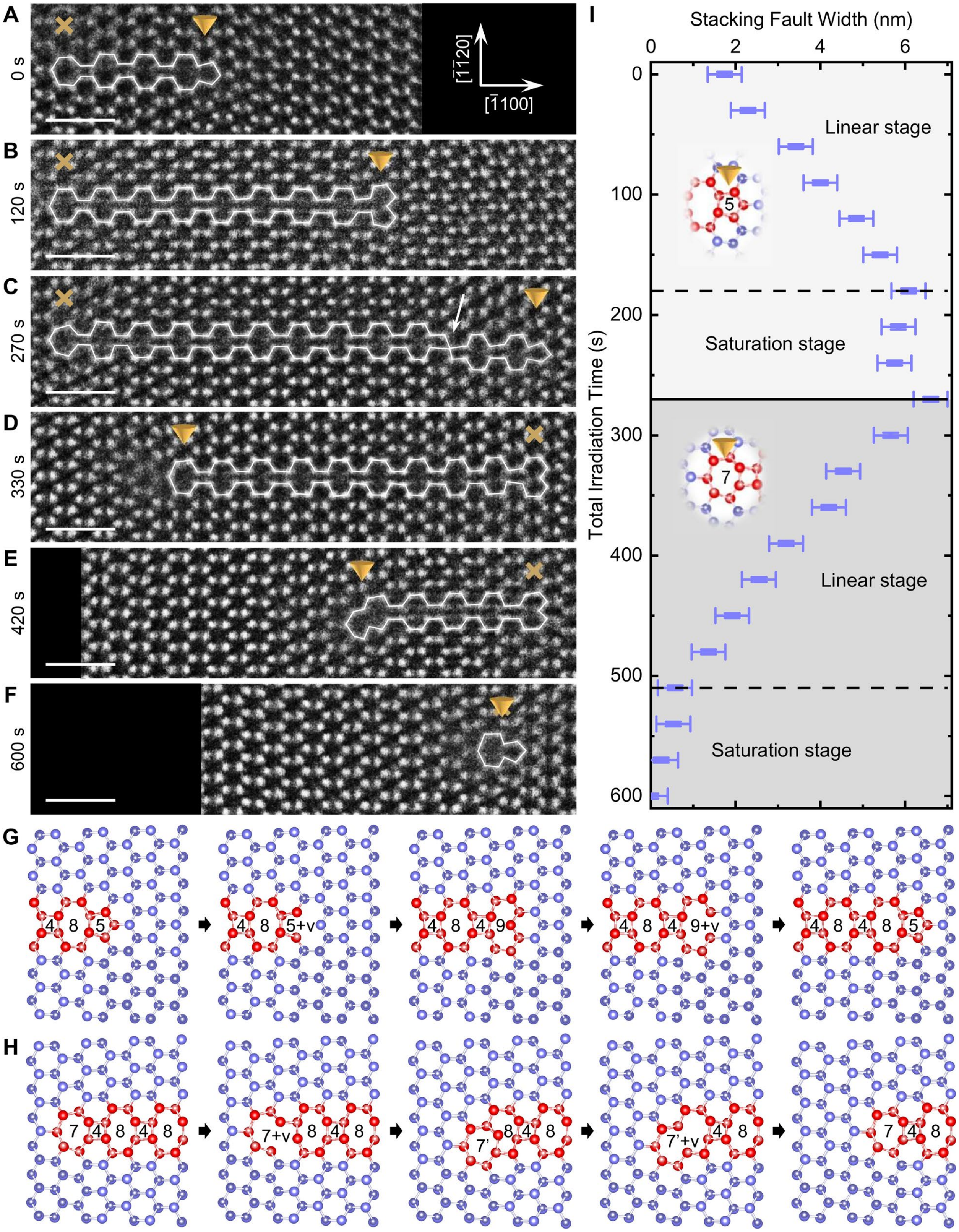

**Fig. 2. Promoting & preventing dissociation through TKO.** (**A** to **F**) HAADF-STEM images series of a single mixed-type dislocation during targeted irradiation. Initially, (A) the SF width is ~1.8 nm. Through the irradiation on 5-atom-ring PD, the dislocation is continuously promoted to

~6.6 nm. The intermediate ((B) ~4.9 nm at 120 s irradiation time) and final states ((C) ~6.6 nm at 270 s irradiation time) are shown, respectively. The final state contains a kinked segment with 4-/4-atom ring. Consequently, through the irradiation on 7-atom-ring, the dislocation is continuously prevented to an undissociated state. The two intermediate ((D) ~4.5 nm at 300 s irradiation time and (E) ~2.6 nm at 480 s irradiation time) and final states (**f**, ~0 nm at 600 s irradiation time) are shown, respectively. Combining frame-by frame observation and theoretical analysis, it was confirmed that (**G**) the climb of 5-atom-ring PD occurs through periodic 5-/9-atom-ring transitions, while (**H**) that of 7-atom-ring PD occurs through periodic 7-/7’-atom-ring transitions. (**I**) The relationship between SF width and irradiation time. Both the 5-atom-ring and 7-atom-ring PD climb processes exhibit linear and saturation stage. The error stems mainly from the assessment of the position of PDs. Scale bars in (A) to (F): 1 nm.

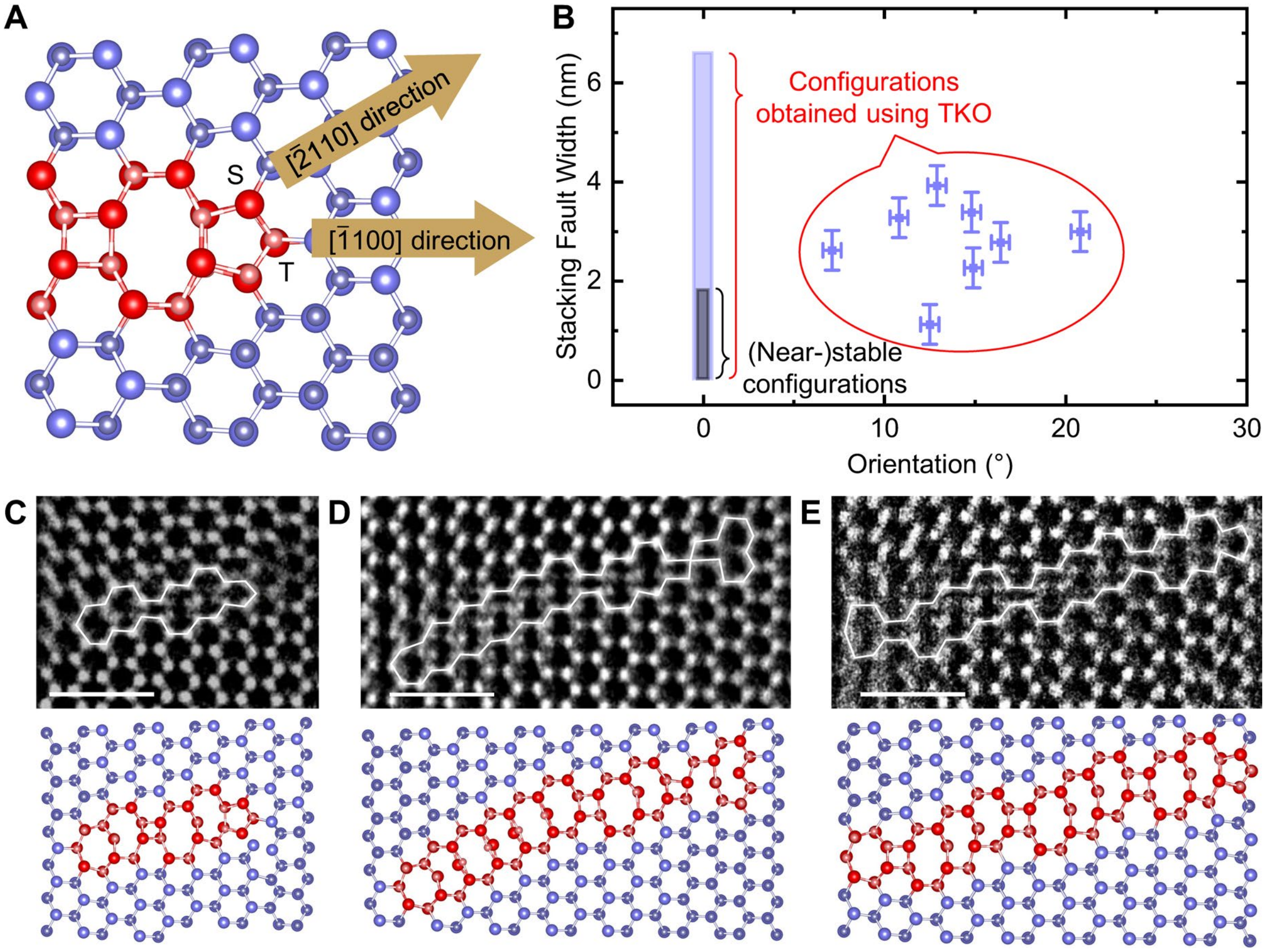

**Fig. 3. Multi-orientation climb of PDs and formation of kinked dissociated structures through TKO.** (**A**) Schematic of the control of multi-orientation climb. By irradiating the top (T) and side (S) sites of a 5-atom-ring PD, respectively, it is possible to induce the climb along the $[\bar{1}100]$ and $[\bar{2}110]$ directions, with the latter being accompanied by a kink in the SF ribbon. (**B**) The climb orientations of the 5-atom-ring PD relative to the fixed 7-atom-ring PD is listed, as well as the corresponding widths of the kinked SFs. The figure also includes the straight SF referred to in Fig. 2, as well as the near-stable core structures reported in previous literature (*26–30*). The corresponding images were shown in (**C** to **E**), with an orientation of (C) 12.5°, (D) 20.8°, and (E) 14.8° relative to $[\bar{1}100]$ direction, respectively. Scale bars in (C) to (E): 1 nm.

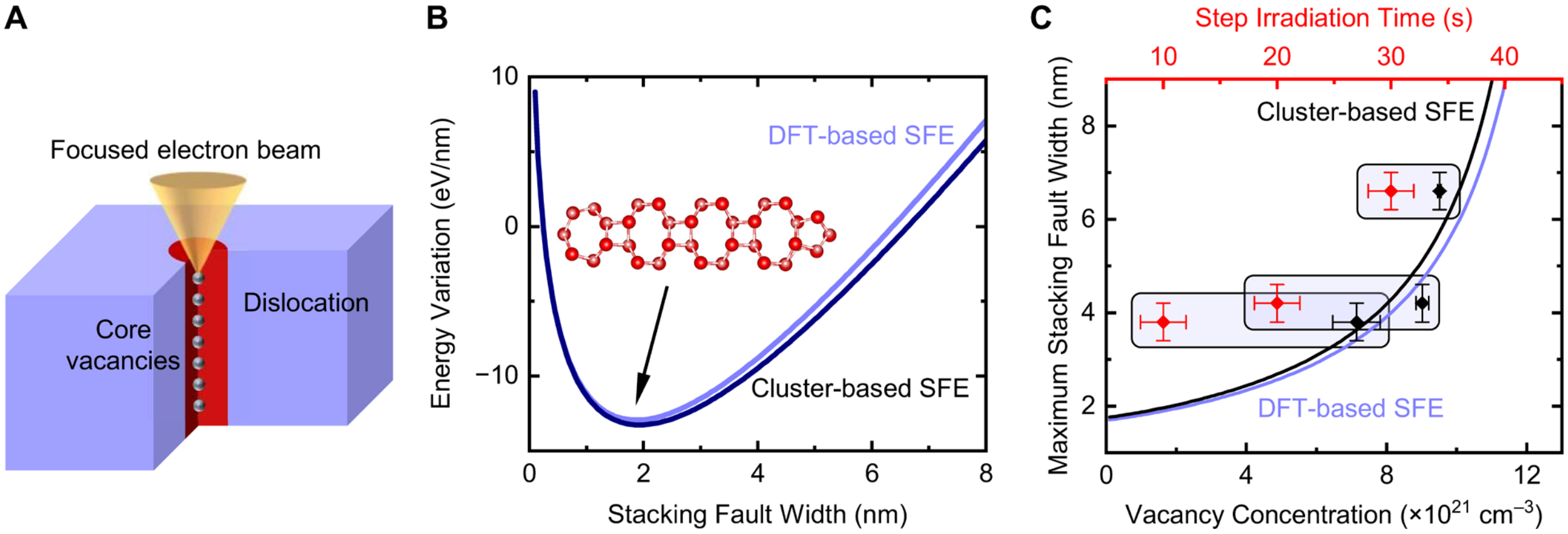

**Fig. 4. Quantitative analysis of irradiation-controlled dislocation climb.** (**A**) Schematic of irradiation-induced supersaturated core vacancies at a dislocation. (**B**) Energy variation of dislocations at different SF widths based on the anisotropic elasticity theory (compared to undissociated dislocations). This does not include variation in core energy. (**C**) It also displays the experimental results showing the relationship between maximum SF width and step irradiation time, alongside the converted radiation-induced vacancy concentration. The step irradiation times and the corresponding vacancy concentrations are indicated within the same box.

# Supplementary Materials for

## Tailoring Dislocations at the Atomic Scale by *in situ* Electron Beam Irradiation

Lin Yao, Han Yang, Mingwei Gao, Xuelin Yang, Yuanyuan Xue, Zhenghao Chen, Faquan Wu, Yingming Song, Beile Chen, Guangxu Ju, Fujun Xu, Ning Tang, Xinqiang Wang, Wei Chen, Bing Huang, Bo Shen

Corresponding author: Xuelin Yang, xlyang@pku.edu.cn; Bing Huang, bing.huang@csrc.ac.cn; Bo Shen, bshen@pku.edu.cn

**The PDF file includes:**

Materials and Methods
Supplementary Text
Figs. S1 to S18
Tables S1 to S2
References

**Other Supplementary Materials for this manuscript include the following:**

Movies S1 to S6

# Materials and Methods

## Growth of GaN samples

Undoped GaN films were grown on 6-inch silicon substrates by metal-organic chemical vapor deposition (MOCVD). A GaN/AlGaN superlattice buffer layer was employed to suppress film cracking. The concentrations of unintentional impurities (carbon, oxygen) were kept below $10^{17}$ $cm^{-3}$ to minimize their influence. The threading dislocation density was measured at approximately $10^{8}$ $cm^{-2}$ using X-ray diffraction (XRD) and cathodoluminescence (CL) methods (see supplementary text session 2 and fig. S2).

## Preparation of TEM samples

STEM samples were prepared using a Thermo Fisher Scientific Helios G4 UX dual-beam focused ion beam (FIB) system. Samples were thinned with a gallium ion beam at 30 kV, with currents progressively reduced from 20 nA to 90 pA. A final cleaning step was performed at 2 kV and 66 pA (fig. S3). Prior to imaging, samples were cleaned for 4 minutes using an oxygen-argon plasma to minimize carbon contamination.

## STEM characterization

Atomic-resolution HAADF-STEM and BF-STEM imaging were performed using an aberration-corrected Thermo Fisher Scientific Themis G2 operated at 300 kV. The probe convergence semi-angle was 30 mrad. The HAADF detector inner and outer collection angles were 39 and 200 mrad. The thickness of the GaN foil was measured to be approximately 34 ± 3 nm using the electron energy loss spectroscopy (EELS) method (see supplementary text session 2 and fig. S4).

## Molecular dynamics simulations of mixed dislocations

An 8,600-atom orthorhombic supercell of wurtzite GaN was constructed using Vienna *Ab initio* Simulation Package (VASP) (*1*) calculations with the Perdew-Burke-Ernzerhof (PBE) functional (*2*) and projector augmented-wave (PAW) method (*3*). The supercell was oriented along $[11\bar{2}0]$, $[\bar{1}100]$, and $[0001]$ in the $x$, $y$, and $z$ directions, respectively. Mixed dislocations with Burgers-vector magnitude $|\mathbf{b}| = 1/2|\mathbf{a} + \mathbf{c}|$ were introduced using Atomsk (*4*) and anisotropic-elasticity displacement fields. A quadrupolar arrangement was adopted to satisfy periodic boundary conditions. Configurations with different dissociation widths were relaxed using large-scale atomic/molecular massively parallel simulator (LAMMPS) (*5*) with the Stillinger-Weber (SW) potential (*6*).

## SF energy calculations

A 96-atom orthorhombic GaN supercell was constructed using PBE-optimized lattice parameters to model the $(11\bar{2}0)$ prismatic SF. The fault was introduced by shifting half of the supercell by $\mathrm{R_{SF}} = 1/2[\bar{1}101]$, forming two SF interfaces under periodic boundary conditions.

Total energies of the faulted and perfect supercells were calculated using VASP (*1*) with the PBE functional (*2*) and PAW method (*3*). The SF energy was obtained from the total-energy difference normalized by the combined area of the two interfaces.

## Supercell–cluster models and first-principles calculations

Supercell–cluster models with varying mixed-dislocation dissociation widths were constructed using PBE-optimized GaN lattice parameters. Each model contained $984 - 2n$ atoms ($n = 0–10$), where $n$ represents the number of GaN pairs removed from the undissociated structure. The models were periodic along [0001], with boundary dangling bonds passivated by pseudo-hydrogen atoms and the outermost three GaN layers fixed to approximate the surrounding bulk crystal. Structural relaxation of the inner GaN region and subsequent static total-energy calculations were performed using VASP (*1*) with the PBE functional (*2*) and PAW method (*3*).

# Supplementary Text

## Session 1: Basic information on mixed-type dislocation in GaN

A mixed-type dislocation in GaN has a Burgers vector of $1/3\langle 11\bar{2}3 \rangle$ and a line direction of $\langle 0001 \rangle$, thus has a $\{1\bar{1}00\}$ glide plane (*7*) (fig. S1A).

For undissociated states, based on differences in the geometric positions of the core centers, two distinct reconstructed core structures can be distinguished: the glide set and the shuffle set (fig. S1B). The glide set core has a 5/7-ring structure with no wrong/dangling bonds (fig. S1C). The shuffle set core has a double 5/6-ring structure, where the central atomic columns split into a Ga atomic column and a N atomic column (fig. S1D). There are Ga and N dangling bonds on the atomic columns immediately adjacent to the Ga and N columns, respectively (refer to the black arrows). These two undissociated structures have been widely proven to be stable (*8–10*).

For dissociated states, the extended structure contains a stacking fault (SF) ribbon bounded by two partial dislocations (fig. S1E). The dissociation reaction is experimentally proved to be (*11*,*12*)

$$1/3[11\bar{2}3] \rightarrow 1/6[11\bar{2}3] + \mathrm{SF}_{1/2[10\bar{1}1]} + 1/6[11\bar{2}3]. \tag{S1}$$

In other words, the Burgers vectors for both partial dislocations are $1/6\langle 11\bar{2}3 \rangle$. The leading partial has a 5-ring structure, while the trailing partial has a 7-ring structure. The SF ribbon, with a displacement vector of $1/2\langle 10\bar{1}1 \rangle$, has a periodic 4/8-ring structure with no wrong/dangling bonds (For more information on SF, see supplementary text session 4).

# Session 2: Details of GaN materials and the corresponding TEM samples

## 2.1 Information on GaN epitaxial films

GaN is a material with a wurtzite structure (fig. S2A). Its key characteristic parameters are listed in table S1. The undoped GaN films were grown on 6-inch silicon substrates by metal-organic chemical vapor deposition (MOCVD) (fig. S2B). Stress is controlled by introducing multiple buffer layers (including GaN/AlGaN superlattices and AlGaN layers) to prevent cracking. The concentrations of unintentional impurities (carbon, oxygen) were kept below $10^{17}$ $cm^{-3}$ to minimize their influence.

The measured X-ray diffraction (XRD) rocking-curve full widths at half maximum (FWHMs) results can be used to estimate the threading dislocation densities (TDDs) with screw- and edge-component in GaN. As shown in fig. S2C, the FWHM at (0002) reflection is 328 arcsec and the FWHM at $(10\bar{1}2)$ reflection is 344 arcsec. Using the mosaic-block model and the simplified Williamson-Smallman relationship, the TDDs are (*13*)

$$\rho_{\text{screw}} = \frac{\beta_{(0002)}^2}{4.35 b_{\text{screw}}^2} \approx 2.2 \times 10^8 \text{ cm}^{-2}, \tag{S2}$$

$$\rho_{\text{edge}} = \frac{\beta_{(10\bar{1}2)}^2}{4.35 b_{\text{edge}}^2} \approx 6.3 \times 10^8 \text{ cm}^{-2}. \tag{S3}$$

Previous studies have shown that the density of pure screw dislocations is considerably lower than that of mixed dislocations (*14*); consequently, the density of mixed dislocations can be estimated at $\sim 2 \times 10^8$ $cm^{-2}$.

Further cathodoluminescence (CL) experimental results can also validate the TDD. In the CL measurement, dislocations terminating at the GaN surface generally appear as localized dark spots because they act as efficient nonradiative recombination centers (*13*); the areal density is therefore obtained by counting well-resolved dark spots over a defined surface area. As shown in fig. S2D, the TDD is approximately $\sim 4 \times 10^8$ $cm^{-2}$, which is comparable to the XRD-based estimations. The two techniques are not expected to give identical values because XRD provides a volume-averaged, component-specific estimate from rocking-curve FWHM, whereas CL gives a near-surface areal density of all dislocation types without separating screw and edge components.

Figure S2E shows a cross-sectional TEM image of the GaN sample, revealing distinct interfaces between the individual layers. The topmost undoped GaN layer is approximately 3 µm thick.

## 2.2 Information on TEM plan-view samples

Plan-view TEM samples were prepared using a Thermo Fisher Scientific Helios G4 UX dual-beam focused ion beam (FIB) system. Samples were thinned with a gallium ion beam at 30 kV, with currents progressively reduced from 20 nA to 90 pA. A final cleaning step was performed at 2 kV and 66 pA. Figure S3 illustrates the specific sample preparation procedure. Prior to imaging, samples were cleaned for 4 minutes using an oxygen-argon plasma to minimize carbon contamination.

As shown in figs. S4A and B, the GaN [0001] plane exhibits a hexagonal-ring atomic structure. Electron energy loss spectroscopy (EELS) was used to characterize the samples and determine their thickness. Based on the principle of the log-ratio thickness measurement, the thickness of TEM sample can be obtained by (*15*)

$$t = \lambda_{\text{imfp}} \ln \frac{I_{\text{t}}}{I_{\text{ZLP}}}, \tag{S4}$$

where $\lambda_{\text{imfp}} \approx 143 \pm 11$ nm is the inelastic mean free path of 300 keV electrons in GaN (16), $I_{\text{t}}$ is the total intensity of the total transmitted intensity recorded in the low-loss region, includes both the zero-loss electrons and those that have suffered inelastic scattering. $I_{\text{ZLP}}$ is the intensity of the zero-loss peak (ZLP). Based on the measured result in fig. S4C, the thickness is

$$t \approx 34 \pm 3 \text{ nm}. \tag{S5}$$

This is sufficient to meet the requirements for electron transparency.

# Session 3: Estimation of focused electron beam size

The size of an electron beam is influenced by the diffraction limit, spherical aberration parameters and beam broadening effects. The contributions of these factors will be discussed in turn below.

## 3.1 Diffraction limit:

The diffraction-limited probe size is estimated using the Rayleigh criterion for a circular aperture: (*15*)

$$d_{\text{diff}} \approx \frac{0.61\lambda}{\alpha}, \tag{S6}$$

Substituting $\lambda = 0.00197 \text{ nm}$ and $\alpha = 0.030 \text{ rad}$:

$$d_{\text{diff}} \approx 0.040 \text{ nm}. \tag{S7}$$

This contribution is negligible.

## 3.2 Spherical aberration:

For a probe-corrected microscope, the residual spherical-aberration contribution can be estimated by (*15*)

$$d_{\text{sph}} \approx \frac{1}{2} C_{\text{s}} \alpha^3, \tag{S8}$$

Using the conservative assumed residual $C_{\text{s}} \sim 1\ \mu\text{m}$ and $\alpha = 0.030 \text{ rad}$,

$$d_{\text{sph}} \approx 0.01 \text{ nm}. \tag{S9}$$

This contribution is also negligible.

## 3.3 Beam broadening effects:

Two broadening mechanisms are relevant:

*Scattering-induced broadening.* For a 40-nm-thick GaN sample at 300 kV, using the Goldstein single-scattering model for thin foils: (*17*)

$$d_{\text{Goldstein}} = 349 \frac{Z}{E_0} \left( \frac{\rho}{A} \right)^{1/2} t^{3/2}, \tag{S10}$$

where $Z = 19$ is average atomic number, $E_0 = 300 \text{ keV}$ is electron beam energy, $\rho = 6.1 \text{ g} \cdot \text{cm}^{-3}$ is mass density of GaN, $A \approx 42 \text{ g} \cdot \text{mol}^{-1}$ is average atomic mass, $t \approx 34 \text{ nm}$ is the thickness of GaN foil. Substituting these parameters to (S10):

$$d_{\text{Goldstein}} \approx 0.53 \text{ nm}. \tag{S11}$$

*Geometric broadening over the sample thickness.* The geometric broadening of a converging beam at a defocus distance $z$ is approximately

$$d_{\text{geom}} \approx z\alpha \approx \frac{\alpha t}{2}, \tag{S12}$$

which is based on the assumption that the probe lies in the mid-plane of the sample. Therefore,

$$d_{\text{geom}} \approx 0.51 \text{ nm}. \tag{S13}$$

### 3.4 Combined estimates

The effective beam size inside the sample can be approximated by

$$d_{\text{eff}} = \sqrt{d_{\text{diff}}^2 + d_{\text{sph}}^2 + d_{\text{Goldstein}}^2 + d_{\text{geom}}^2}, \tag{S14}$$

Substituting equations (S7)(S9)(S11)(S13),

$$d_{\text{eff}} \approx 0.74 \text{ nm}. \tag{S15}$$

This value is comparable to the measured value: $0.79 \pm 0.13$ nm (fig. S5).

# Session 4: Detailed description of the climb process in partial dislocations

For 5-atom-ring PD, the conventional climb pathway involves periodic transitions between the 5-atom-ring and 9-atom-ring structures, as shown in Fig. 2G in the main text. However, given that the electron beam size exceeds the lattice constant $a$, it is also possible for two vacancy columns to be absorbed simultaneously. In this case, the 5-atom-ring PD will directly transform into a structure identical to itself (fig. S6A). Similarly, the original 9-atom-ring PD will also directly transform into a structure identical to itself (fig. S6B).

For 7-atom-ring PD, the conventional climb pathway involves periodic transitions between the 7-atom-ring and 7’-atom-ring structures, as shown in Fig. 2H in the main text. However, for the same reason, it is also possible for two vacancy columns to be absorbed simultaneously. In this case, the 7-atom-ring PD will directly transform into a structure identical to itself (fig. S11A). Similarly, the original 7’-atom-ring PD will also directly transform into a structure identical to itself (fig. S11B).

## Session 5: Basic information on $1/2\langle 1\bar{1}01\rangle\{1\bar{1}00\}$ prismatic stacking faults in GaN

The 4/8-ring stacking fault, also referred as prismatic stakcing fault (PSF), is an intrinsic SF in wurtzite crystals. According to the Drum-Northrup model (*18*,*19*), the displacement vector of PSF is $1/2\langle 1\bar{1}01\rangle$ and it lies on the $\{1\bar{1}00\}$ plane (fig. S9). This translation operation does not involve the addition or removal of any atomic planes; it therefore differs from the $1/6\langle 11\bar{2}3\rangle$ displacement vector proposed in some studies (*12*). The $1/2\langle 0001\rangle$ component of the displacement vector eliminates all wrong bonds (figs. S9B and C). Consequently, this PSF has a relatively low stacking fault energy (SFE), which is why mixed dislocation tends to reduce its elastic properties through dissociation. Table S2 lists the calculated SFE values and compares them with those reported in other literature.

In practice, the PSF cannot usually remain perfectly flat, and steps may occur during the irradiation control process (Fig. 2C). These steps extend in the [0001] direction and constitute a one-dimensional defect. The cores of these steps are 4/4- and 8/8-rings. Such steps are typically unstable and can be transferred or eliminated under electron excitation through conservative processes of atomic rearrangement. The migration barrier of this atomic rearrangement process is ~ 6.0 eV $nm^{-2}$ (fig. S10).

# Session 6: Energetic consideration of dislocation dissociation

## 6.1 Energy difference based on an anisotropic dislocation theory

Based on an anisotropic dislocation theory, the self-energy of the two partial mixed dislocation is (*20*)

$$E_{\text{self-partial}} = 2 \times \frac{1}{4\pi}\left(K_{\text{e}} b_{\text{e}}^2 \ln\frac{R}{r_{\text{oe}}} + K_{\text{s}} b_{\text{s}}^2 \ln\frac{R}{r_{\text{os}}}\right) + E_{\text{core-partial}}, \tag{S16}$$

where $K_{\text{e}} = (C_{11}^2 - C_{12}^2)/2C_{11}$ and $K_{\text{s}} = C_{44}$. The interaction energy of the partial dislocations is

$$E_{\text{interaction}} = -\frac{1}{2\pi}(K_1 b_{\text{e}}^2 + K_{\text{s}} b_{\text{s}}^2)\ln\frac{r}{R}, \tag{S17}$$

The self-energy of an undissociated mixed dislocation is

$$E_{\text{self-undis}} = \frac{1}{4\pi}\left(K_{\text{e}} a^2 \ln\frac{R}{r_{\text{oe-undis}}} + K_{\text{s}} c^2 \ln\frac{R}{r_{\text{os-undis}}}\right) + E_{\text{core-undis}}, \tag{S18}$$

Therefore, the energy difference between the dissociated and undissociated dislocations is

$$\begin{aligned} \Delta E &= E_{\text{self-partial}} + E_{\text{interaction}} + \gamma r - E_{\text{self-undis}} \\ &= \gamma r - \frac{K_{\text{e}} b_{\text{e}}^2}{2\pi}\ln\frac{r}{r_{\text{oe}}} - \frac{K_{\text{s}} b_{\text{s}}^2}{2\pi}\ln\frac{r}{r_{\text{os}}} + \Delta E_{\text{core}}, \end{aligned} \tag{S19}$$

This yields the expression given in the main text (excluding the vacancy-related term).

## 6.2 Energy difference based on an isotropic dislocation theory

Based on an isotropic dislocation theory, the self-energy of the two partial mixed dislocation is (*20*)

$$\begin{aligned} E_{\text{self-partial}} &= 2 \times \frac{\mu}{4\pi}\left(b_{\text{s}}^2 + \frac{b_{\text{e}}^2}{1-\nu}\right)\ln\frac{R}{r_{\text{c}}} + E_{\text{core-partial}} \\ &= \frac{\mu}{8\pi}\left(c^2 + \frac{a^2}{1-\nu}\right)\ln\frac{R}{r_{\text{c}}} + E_{\text{core-partial}}, \end{aligned} \tag{S20}$$

The interaction energy of the partial dislocations is

$$E_{\text{interaction}} = -\frac{\mu}{8\pi}\left(c^2 + \frac{a^2}{1-\nu}\right)\ln\frac{r}{R}, \tag{S21}$$

The self-energy of an undissociated mixed dislocation is

$$E_{\text{self-undis}} = \frac{\mu}{4\pi}\left(c^2 + \frac{a^2}{1-\nu}\right)\ln\frac{R}{r_{\text{c}}} + E_{\text{core-undis}}, \tag{S22}$$

Therefore, the energy difference between the dissociated and undissociated dislocations is

$$\begin{aligned} \Delta E &= E_{\text{self-partial}} + E_{\text{interaction}} + \gamma r - E_{\text{self-undis}} \\ &= \gamma r - \frac{\mu}{8\pi}\left(c^2 + \frac{a^2}{1-\nu}\right)\ln\frac{r}{r_{\text{c}}} + \Delta E_{\text{core}}, \end{aligned} \tag{S23}$$

Figure S13 compares the energy differences given by equations (S19) and (S23). Compared with the experimental results, the anisotropy theory provides a more accurate description of the structure with the lowest energy.

# Session 7: Simulations and calculations of dislocations and stacking faults

## 7.1. Atomistic construction and relaxation of mixed dislocations

The equilibrium lattice parameters of wurtzite GaN were obtained using the VASP (*1*), employing the PBE exchange-correlation functional (*2*) and PAW method (*3*). An orthorhombic supercell containing 8,600 atoms was constructed using the optimized lattice parameters, with a supercell size of $43a \times 25\sqrt{3}a \times c$. Mixed dislocations with line directions along [0001] and Burgers-vector magnitude $|\mathbf{b}| = 1/2|\mathbf{a} + \mathbf{c}|$ were introduced using Atomsk (*4*) with displacement fields derived from anisotropic elasticity theory. The dislocations were arranged in a quadrupole with opposite Burgers vectors between the two diagonals, yielding a zero net Burgers vector.

The dissociation of mixed dislocations involves the climb of the 5- and 7-membered-ring partial dislocations (5-PD and 7-PD), accompanied by atomic reconstruction at their cores. To construct initial configurations with varying dissociation lengths, $n$ GaN pairs ($n$ = 0–26) were removed from one dislocation core and an equal number were added to a neighboring core (fig. S14).

All configurations were subjected to energy minimization using LAMMPS (*5*) with a SW potential for GaN (*6*). Energy minimization was performed under periodic boundary conditions in all three directions, with a prescribed force tolerance of $10^{-6}$ eV $Å^{-1}$.

## 7.2. Prismatic stacking-fault models and energy calculations

A 96-atom orthorhombic supercell of wurtzite GaN was constructed using the PBE-optimized lattice parameters. The $X$, $Y$, and $Z$ axes were oriented along $[11\bar{2}0]$, $[\bar{1}100]$, and [0001], respectively, with lattice-vector lengths of $6a \times 2\sqrt{3}a \times c$. A prismatic stacking fault on the $(11\bar{2}0)$ plane was introduced by displacing one half of the supercell relative to the other by $R_{\mathrm{SF}} = 1/2[\bar{1}100]$. As shown in fig. S9C, under periodic boundary conditions, the displaced and undisplaced regions meet at both the internal midplane and the periodic boundary along $X$, forming two stacking-fault interfaces.

The SFE was determined from the total-energy difference between the faulted supercell and a perfect GaN reference supercell with identical atomic composition and lattice vectors. The SFE per interface was defined as

$$\gamma_{\mathrm{SF}} = \frac{E_{\mathrm{SF}} - E_{\mathrm{perfect}}}{2A_{\mathrm{SF}}}, \tag{S24}$$

where $E_{\mathrm{SF}}$ and $E_{\mathrm{perfect}}$ denote the total energies of the faulted and perfect supercells, respectively, and $A_{\mathrm{SF}}$ is the area of a single interface. The resulting $\gamma_{\mathrm{SF}}$ is approximately 5.89 eV $nm^{-2}$.

The calculations were performed using VASP (*1*) with the PBE functional (*2*) and PAW method (*3*), a plane-wave cutoff of 520 eV, and a $\Gamma$-centered $1 \times 2 \times 4$ k-point mesh. The electronic and force convergence thresholds were set to $10^{-6}$ eV and 0.02 eV $Å^{-1}$, respectively.

## 7.3. Construction of supercell-cluster models and first-principles calculations

Supercell-cluster models with varying mixed-dislocation dissociation widths are constructed using PBE-optimized lattice parameters. Each model contains $984 - 2n$ atoms ($n = 0–10$), comprising $440 - n$ Ga atoms, $440 - n$ N atoms, and 104 pseudo-hydrogen atoms, where n denotes the number of GaN pairs removed relative to the undissociated configuration. The models retain periodicity along the [0001] dislocation line with an axial repeat length of $c$. Based on vacuum-spacing convergence tests, each model is centered in a transverse simulation cell of 71 Å × 81 Å, providing a minimum separation of 19 Å between neighboring periodic images. The outermost three layers are fixed to approximate the constraints imposed by the surrounding bulk crystal, while Ga- and N-terminated dangling bonds are passivated with pseudo-hydrogen atoms having fractional valence electron counts of 1.25 and 0.75, respectively (*21*). The structure of the $n = 6$ supercell-cluster model is illustrated in fig. S15A.

First-principles calculations are performed using VASP with the PBE functional and PAW method. The inner GaN atoms are relaxed with the outer GaN layers and pseudo-hydrogen atoms fixed, using a force convergence threshold of 0.02 eV $Å^{-1}$. Total energies are subsequently evaluated at the optimized geometries using a Γ-centered $1 \times 1 \times 4$ k-point mesh, with a plane-wave cutoff of 520 eV and an electronic convergence threshold of $10^{-5}$ eV.

### 7.4. Estimation of the effective SFE from extended dissociation configurations

To estimate the energetic cost of stacking-fault expansion, three configurations with relatively large dissociation widths ($n$ = 6, 8, and 10) are selected to reduce short-range core effects. The SF area $A_n$ is determined from the average ribbon width measured on the Ga and N sublattices and the axial repeat length $c$.

To account for differences in the number of GaN pairs, the cluster energies are corrected relative to the $n = 6$ configuration:

$$\tilde{E}_n = E_n + (N_6 - N_n)\mu_{\text{GaN}}, \tag{S25}$$

Here, $E_n$ and $\tilde{E}_n$ are the original and composition-corrected total energies, respectively, $N_n$ is the number of GaN pairs in configuration $n$, and $\mu_{\text{GaN}}$ is the DFT energy per formula unit of bulk wurtzite GaN.

We fit $A_n$ and $E_n$ independently as functions of $n$ by least squares

$$\begin{aligned} A_{\text{fit}}(q) &= m_A q + d_A, \\ \tilde{E}_{\text{fit}}(q) &= m_E q + d_E, \end{aligned} \tag{S26}$$

where $m_A$ and $m_E$ are the slopes and $d_A$ and $d_E$ are the intercepts. Figure S15B shows the fit for the SF area and its slope $m_A$, and fig. S15C shows the fit for the composition-corrected total energy and its slope $m_E$. The effective SFE is given by

$$\gamma_{\text{eff}} = \frac{m_E}{m_A} \approx 5.72 \text{ eV} \cdot \text{nm}^{-2}, \tag{S27}$$

This value represents the average increase in composition-corrected total energy per unit increase in stacking-fault area over the selected dissociation range. It is interpreted as an effective SFE because residual elastic interactions, core reconstruction, and finite-cluster boundary effects may contribute to the fitted energy slope.

## Session 8: Calculation of the maximum transfer energy for Ga and N atoms

The maximum kinetic energy transferred from a 300 kV electron to a target atom in a head-on elastic collision is given by the relativistic kinematic expression: (*22*)

$$E_{\text{max}} = \frac{2ME(E + 2mc^2)}{(M + m)^2c^2 + 2ME}, \tag{S28}$$

where $E = 300 \text{ keV}$ is the incident electron energy, $M$ is the target atom mass, and $m$ is the electron rest mass. For N ($M_{\text{N}} \approx 14.007$ u) and Ga ($M_{\text{Ga}} \approx 69.723$ u), the maximum transfer energies are:

$$E_{\text{max,N}} \approx 44 \text{ eV}, \tag{S29}$$

$$E_{\text{max,Ga}} \approx 9 \text{ eV}. \tag{S30}$$

The maximum transfer energy value for N is higher than the previously reported maximum displacement energy value (*23–25*), while the value for Ga is lower (fig. S18).

## Session 9: Eliminate the effects of electron beam heating on the sample

Under steady-state conditions, the temperature rise $\Delta T$ in GaN caused by continuous electron beam irradiation can be estimated as: (*22*)

$$\Delta T = \frac{I\langle E\rangle}{4\pi\kappa\lambda_{\mathrm{imfp}}}\left[0.58 + 2\ln\left(\frac{2R_0}{d}\right)\right], \tag{S31}$$

where $I = 40\ \mathrm{pA}$ is beam current, $\langle E\rangle \approx 25\ \mathrm{eV}$ is the mean energy loss per inelastic scattering event (taking the upper limit of the GaN plasmon range, fig. S4C), $\lambda_{\mathrm{imfp}} \approx 143\ \mathrm{nm}$ is inelastic mean free path for 300 keV electrons in GaN (*16*), $\kappa \approx 200\ \mathrm{W \cdot m^{-1} \cdot K^{-1}}$ is thermal conductivity, $R_0 \sim d/2$ is distance to heat sink. Substituting these values:

$$\Delta T \approx 1.6 \times 10^{-6}\ \mathrm{K}. \tag{S32}$$

Therefore, the effect of beam heating can be neglected.

# Session 10: Eliminate the effects of electron beam sputtering on the sample

## 9.1 Mott Cross-Section and Sputtering Yield

As nitrogen atoms are more prone to dislocation, we shall first consider the sputtering behavior of N. The Mott differential cross-section for relativistic electron scattering is used: (*27*)

$$\frac{\mathrm{d}\sigma_{\mathrm{M}}(\theta)}{\mathrm{d}\Omega} = \frac{\mathrm{d}\sigma_R(\theta)}{\mathrm{d}\Omega}\left[1 - \beta^2 \sin^2\frac{\theta}{2} + \pi\alpha\beta \sin\frac{\theta}{2}\left(1 - \sin\frac{\theta}{2}\right)\right], \tag{S33}$$

with the Rutherford cross-section:

$$\frac{\mathrm{d}\sigma_R(\theta)}{\mathrm{d}\Omega} = \left(\frac{Ze^2}{8\pi\varepsilon_0 m_0 c^2}\right)^2 \left(\frac{1-\beta^2}{\beta^4}\right)\csc^4\frac{\theta}{2}, \tag{S34}$$

For sputtering, the relevant scattering angle is $\theta = \pi$ (head-on collision). At $\theta = \pi$,

$$\left(\frac{\mathrm{d}\sigma_{\mathrm{M}}(\theta)}{\mathrm{d}\Omega}\right)_{\pi} \approx 4.21 \times 10^{-11}\ \mathrm{nm}^2, \tag{S35}$$

To obtain an order-of-magnitude sputtering cross-section, the differential cross-section is multiplied by a characteristic solid angle. For a head-on collision, $\Delta\Omega \sim \pi$, thus:

$$\sigma_{\mathrm{knock-on,N}} \sim \pi\left(\frac{\mathrm{d}\sigma_{\mathrm{M}}(\theta)}{\mathrm{d}\Omega}\right)_{\pi} \approx 1.3 \times 10^{-10}\ \mathrm{nm}^2, \tag{S36}$$

This is $\sim 10^{-10}\ \mathrm{nm}^2$ per N atom.

## 9.2 Sputtered Atom Count per Unit Dose

The number of N atoms sputtered per incident electron per unit area is:

$$Y_{\mathrm{N}} = \sigma_{\mathrm{knock-on,N}} \times N_{\mathrm{N}}, \tag{S37}$$

where $N_{\mathrm{N}} = n_{\mathrm{N}}t \approx 3.0 \times 10^3\ \mathrm{nm}^{-2}$ is the areal density of nitrogen atoms in GaN. Thus:

$$Y_{\mathrm{N}} \approx 3.9 \times 10^{-7}\ \text{N atoms per incident}, \tag{S38}$$

For a typical STEM dwell time of $\tau \sim 10\ \mathrm{\mu s}$ per pixel and a beam current of 40 pA, the number of electrons per dwell is:

$$N_{\mathrm{e}} = \frac{I\tau}{e} \approx 2.5 \times 10^3\ \text{electrons}, \tag{S39}$$

Thus, the number of N atoms sputtered per pixel dwell is:

$$N_{\mathrm{Sputtered}} = Y_{\mathrm{N}}N_{\mathrm{e}} \approx 1.0 \times 10^{-3}, \tag{S40}$$

This means that, on average, it would take $\sim 10^3$ pixel dwells (i.e., repeated scanning over the same area for milliseconds to seconds of cumulative dwell) to remove even a single nitrogen atom by direct knock-on sputtering. Even when accounting for the fact that the sputtering of surface atoms is several times lower than that of bulk atoms (*28*), the number of sputtered atoms for any typical imaging or spectroscopy acquisition is far below one per irradiated area. It is foreseeable that the sputtering of Ga atoms will be more difficult.

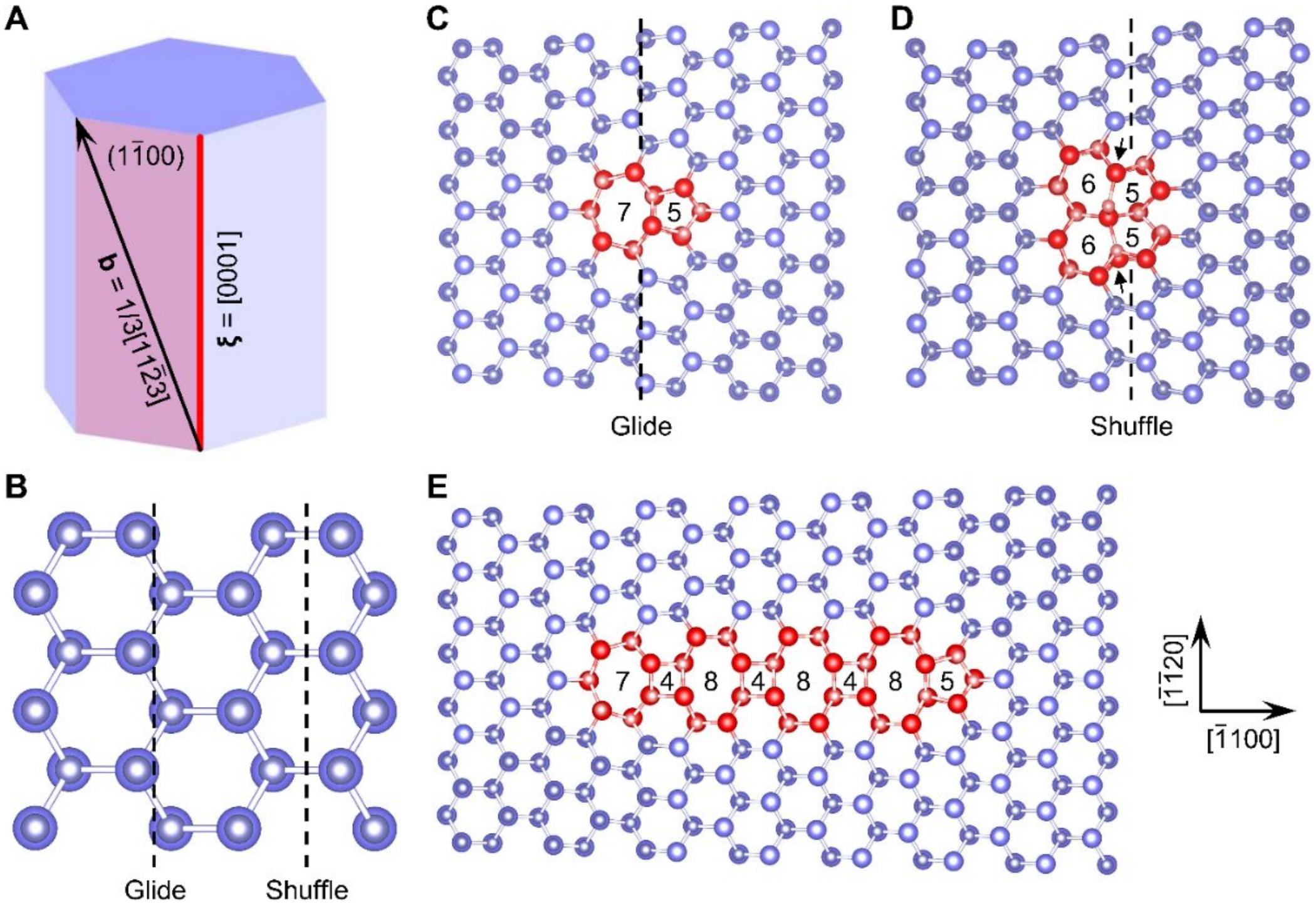

**Fig. S1. Core structures of the $1/3\langle 11\bar{2}3\rangle\{1\bar{1}00\}$ dislocations in GaN.**

(**A**) Geometric characteristics of the mixed dislocation: Burgers vector $1/3[11\bar{2}3]$, dislocation line direction $[0001]$, glide plane $(1\bar{1}00)$. (**B**) Schematic of the two sets of $\{1\bar{1}00\}$ prismatic planes: the glide plane and the shuffle plane. (**C**) Reconstructed core structures of an undissociated state on the glide plane, showing 5/7-atom-ring with no dangling or wrong bonds. (**D**) Reconstructed core structures of an undissociated state on the shuffle plane, showing double 5/6-atom-ring with dangling bonds on the atomic columns immediately adjacent to the Ga and N columns, respectively (refer to the black arrows). (**E**) Reconstructed core of a dissociated state, consisting of a 5-atom-ring PD, a 7-atom-ring PD, and a periodic 4/8-atom-ring SF ribbon.

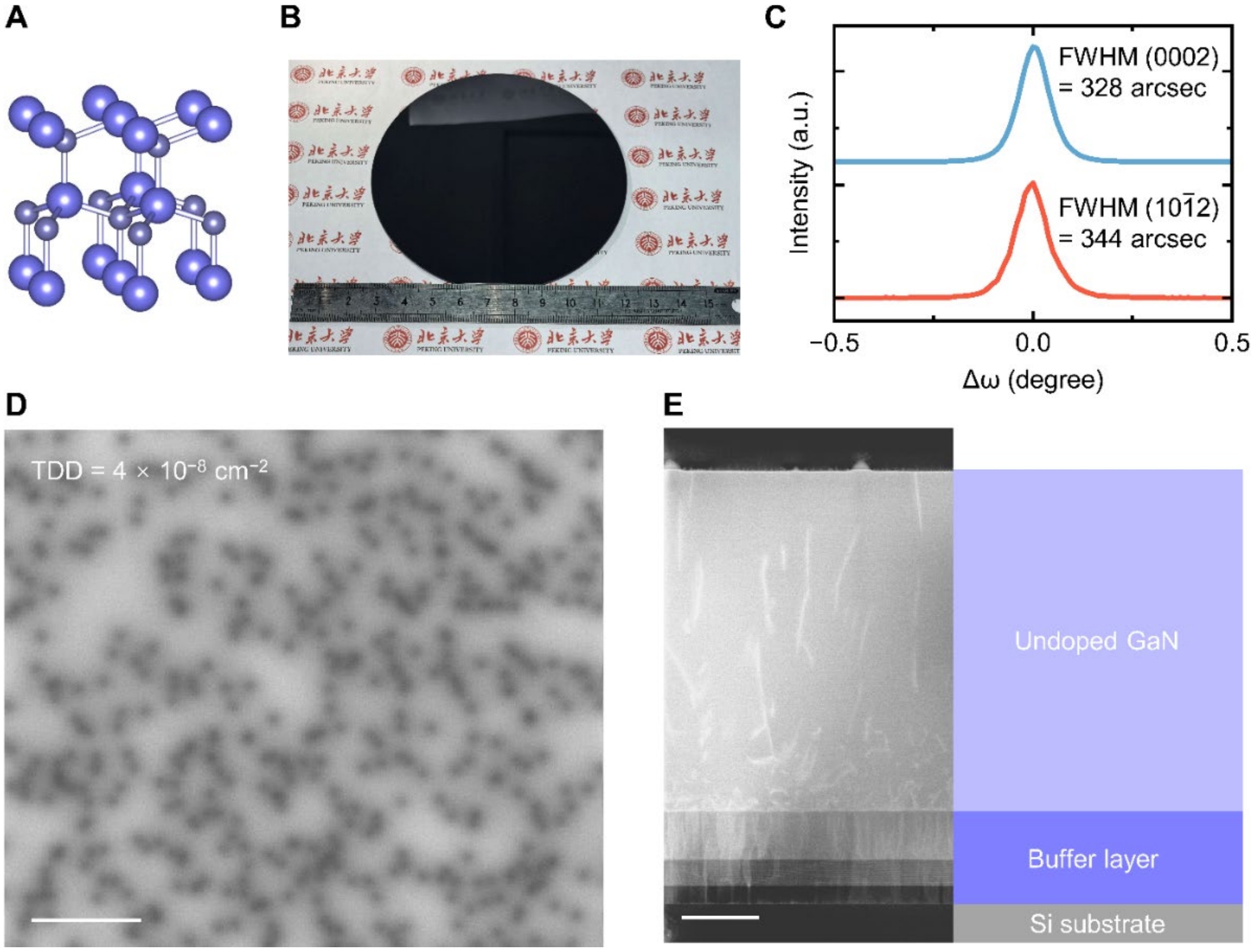

**Fig. S2. Characteristic parameters and structure of the GaN-on-Si film.**
(**A**) Atomic structure of wurtzite GaN unit cell. (**B**) Optical photograph of a GaN epitaxial film on a 6-inch Si substrate. (**C**) XRD (0002) and ($10\bar{1}2$) results of GaN film. (**D**) CL image of the GaN film, with a counted TDD of $\sim 4 \times 10^{8}$ $cm^{-2}$. (**E**) Cross-sectional STEM-HAADF image of GaN epitaxial film. Scale bar: (D) 2 μm; (E) 1 μm.

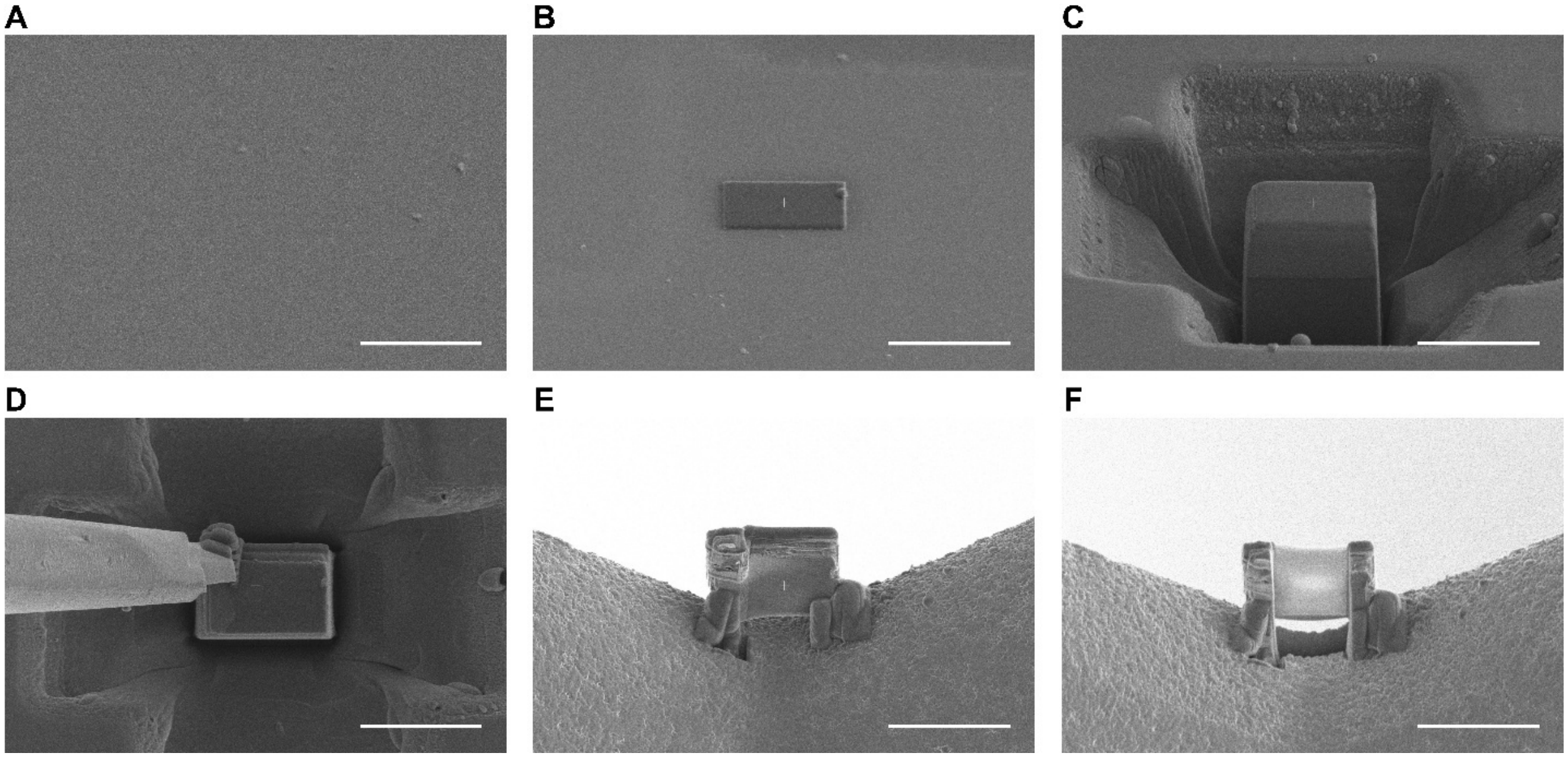

**Fig. S3. Preparation of the GaN plan-view TEM sample.**

On the initial GaN surface (**A**), a 500 nm protective carbon layer is deposited (**B**). Next, perform oblique etching around the deposited area (**C**) and use the ‘easy lift’ method to remove the sample (**D**). Transfer the sample onto the copper foil (**E**), then thin and clean the sample (**F**).

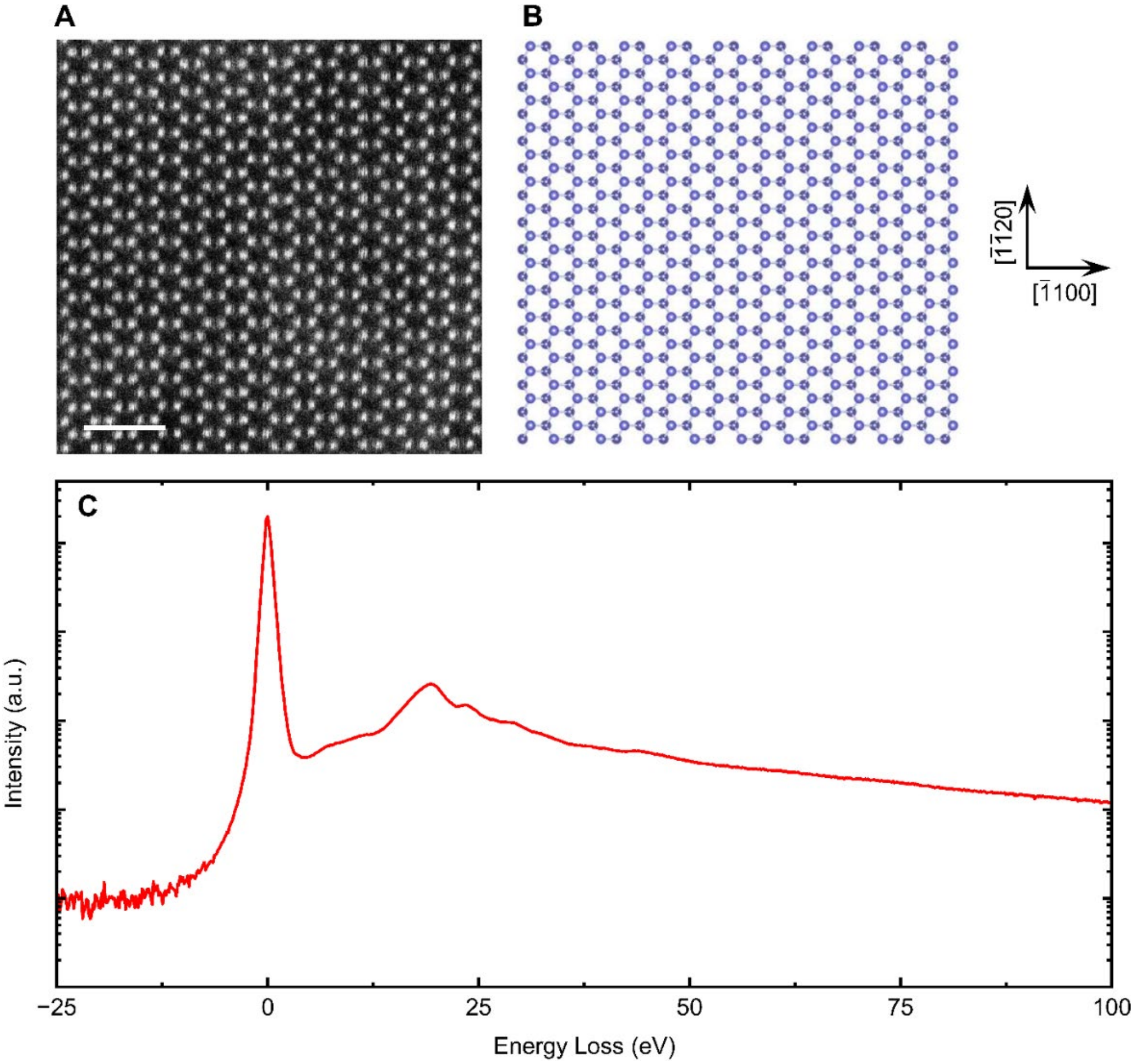

**Fig. S4. Information of the GaN plan-view TEM sample.**

(**A**) Projection of the GaN atomic structure characterized in [0001] orientation. (**B**) The corresponding ball-and-stick structure. (**C**) Low-loss EELS spectra of the plan-view sample. Scale bar: (A) 1 nm.

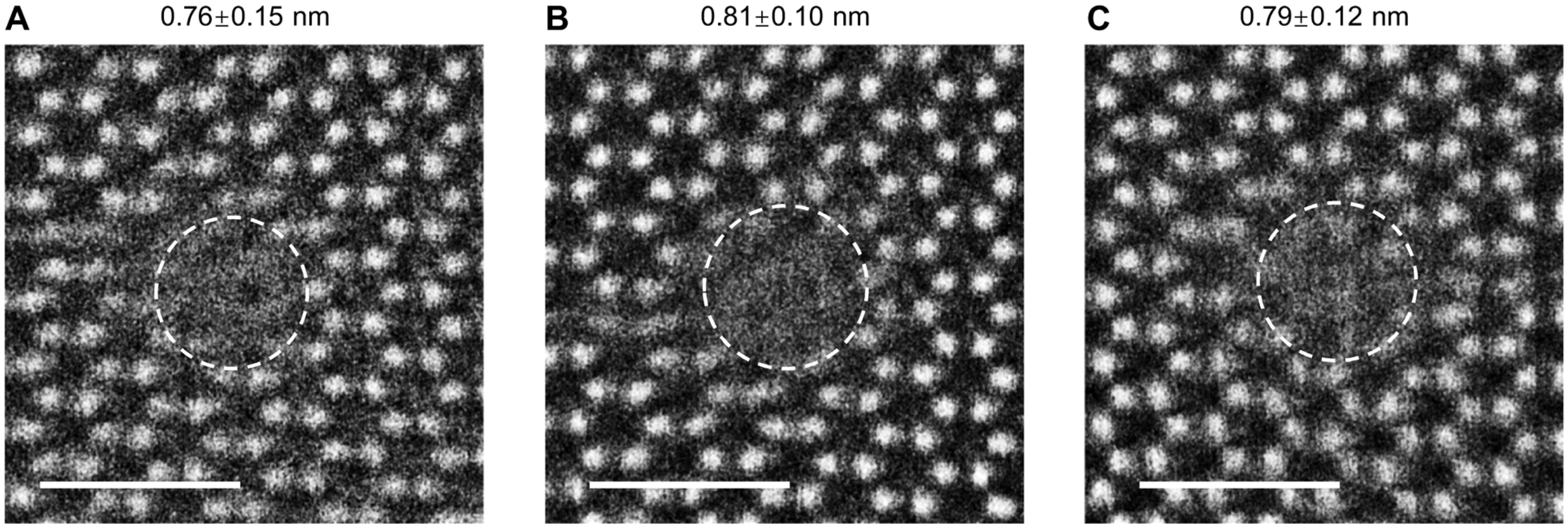

**Fig. S5. Measurement and calculation of FEB sizes.**

(**A** to **C**) Three TEM images taken after FEB irradiation show distinct disorder in the irradiated regions. The measured diameters are 0.76 ± 0.15 nm, 0.81 ± 0.10 nm, 0.79 ± 0.12 nm, respectively. The average size of FEB is 0.79 ± 0.13 nm. Scale bar: (A to C) 1 nm.

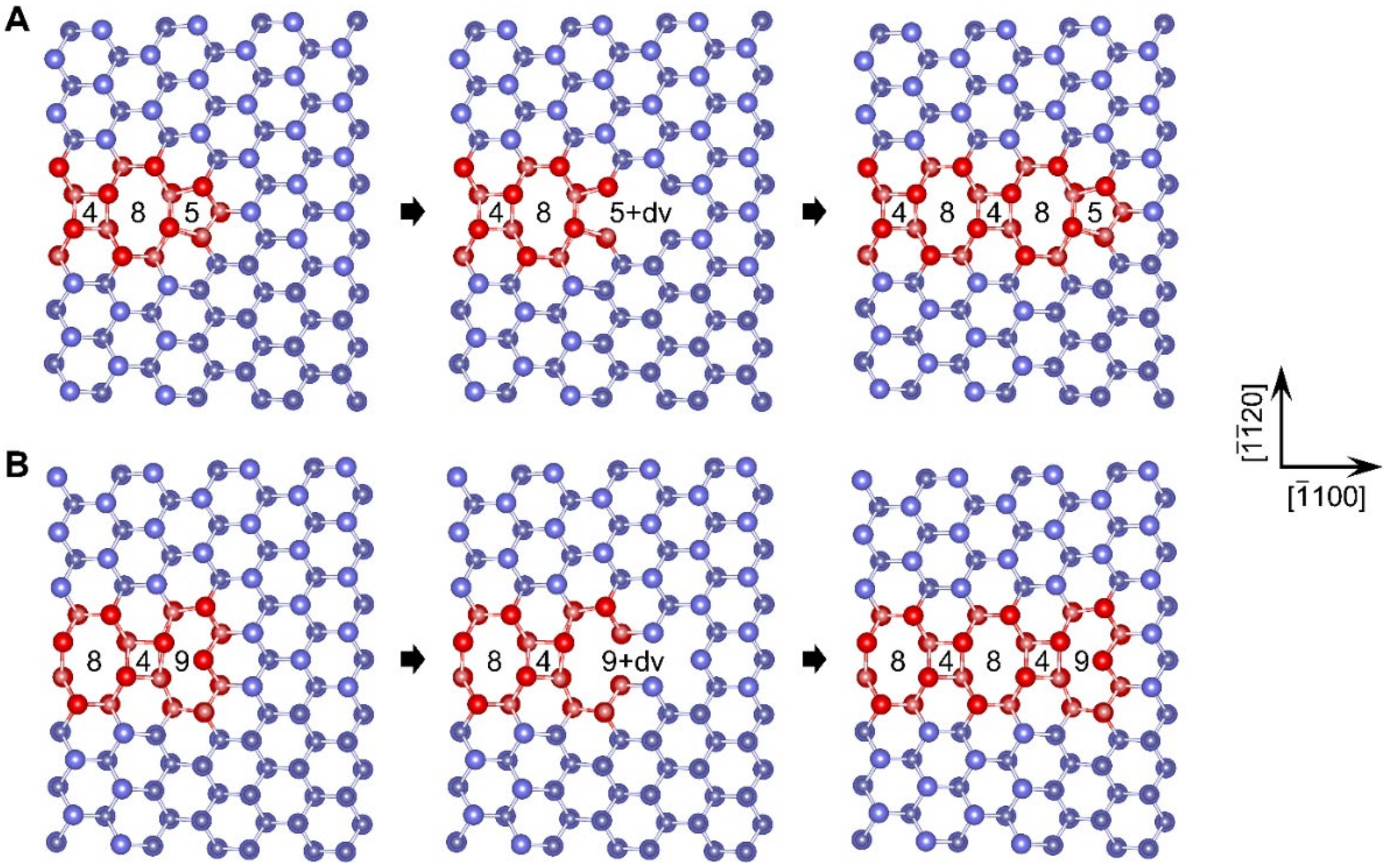

**Fig. S6. Double-vacancies absorption process of dissociation extension.**

(**A**) An initial 5-atom-ring PD can be directly transformed into the next 5-atom-ring structure by absorbing two columns of vacancies. (**B**) An initial 9-atom-ring PD can be directly transformed into the next 9-atom-ring structure by absorbing two columns of vacancies.

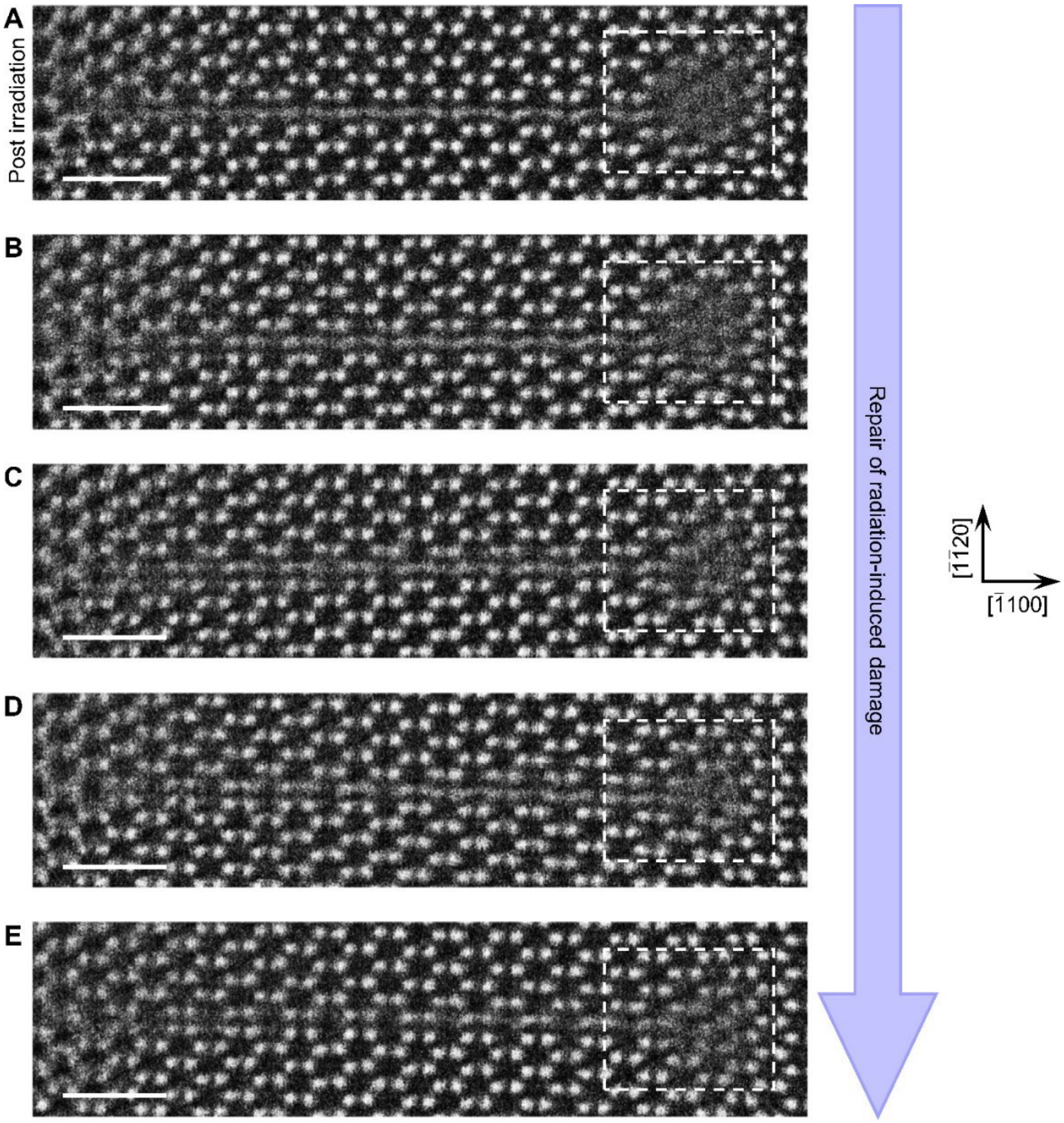

**Fig. S7. Frame-by-frame evolution of irradiation damage in a 5-atom-ring PD.**

(**A** to **E**) As time passes, the damage caused by irradiation gradually undergoes self-recovery. Scale bar: (A to E) 1 nm.

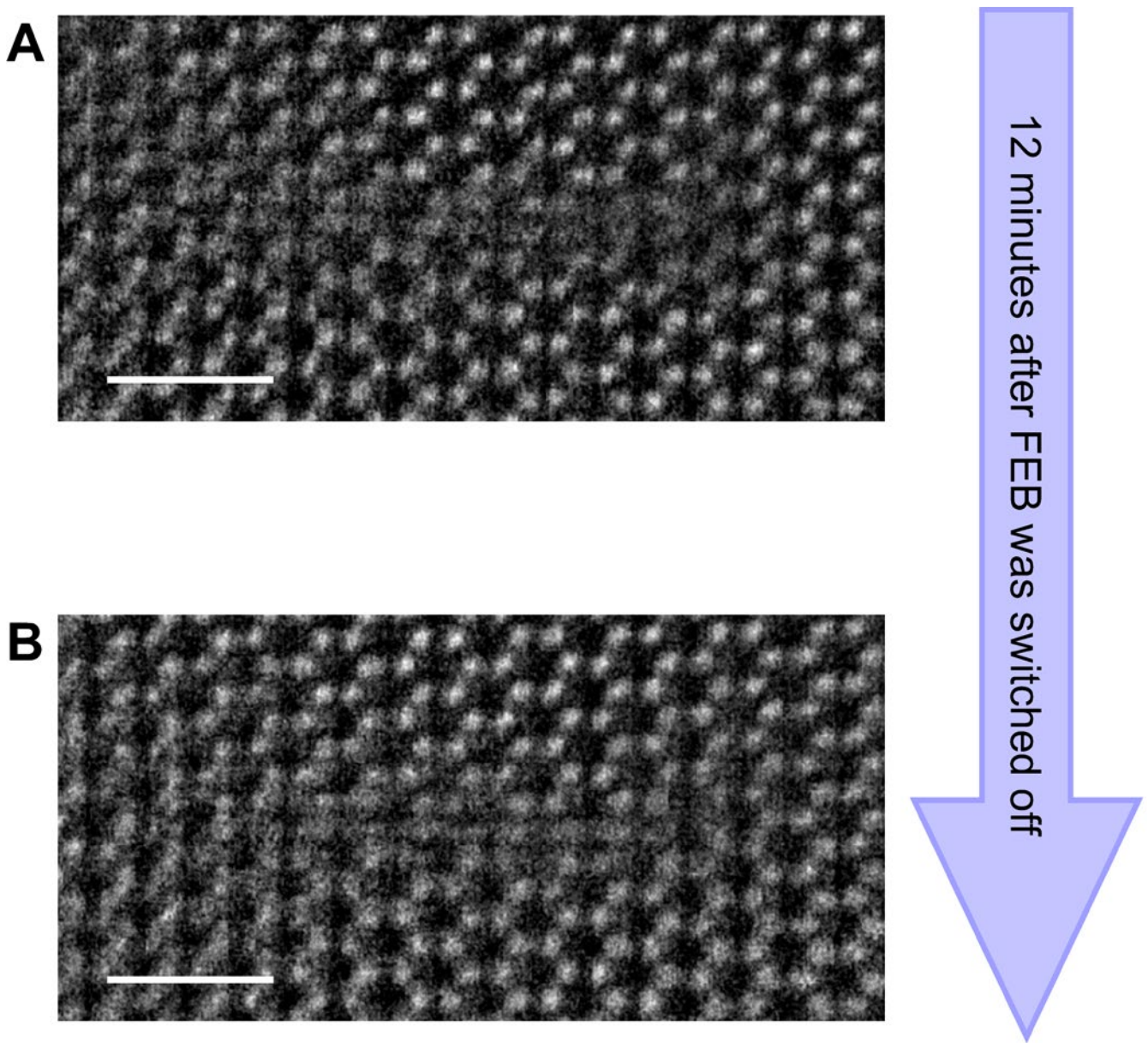

**Fig. S8. Stability of the metastable core configuration after the FEB was switched off.**
Twelve minutes after the FEB was switched off, the post irradiated core configuration (**A**) remains largely stable (**B**). Scale bar: (A to B) 1 nm.

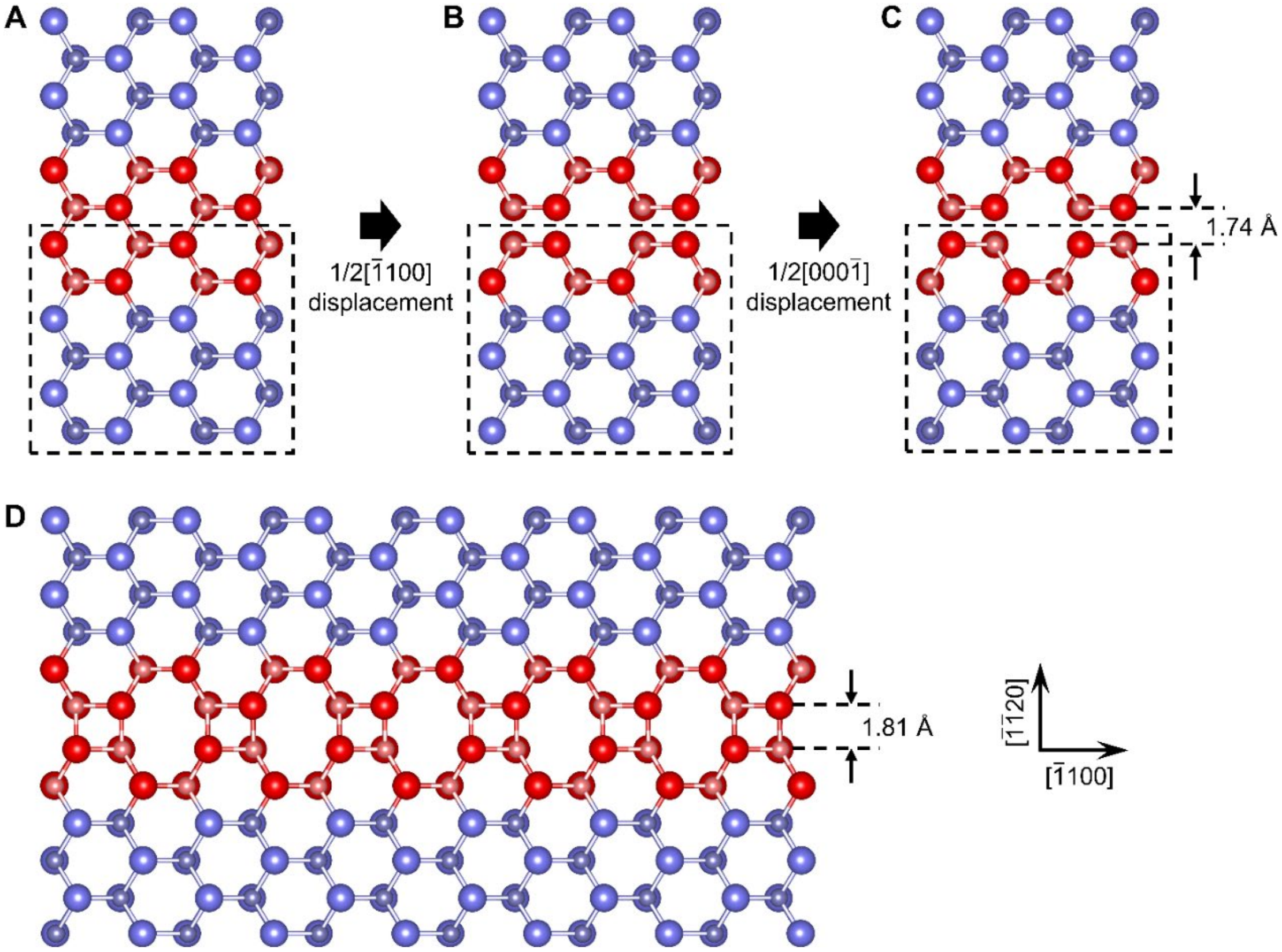

**Fig. S9. Construction of prismatic stacking faults.**
For the initial GaN structure (**A**), half of the supercell was displaced by $1/2[\bar{1}100]$ (**B**) and $1/2[000\bar{1}]$ (**C**), followed by structural relaxation to obtain the final stable structure (**D**). The distance between the two layers of atoms in the SF core relaxed from the initial value of 1.74 Å to 1.96 Å.

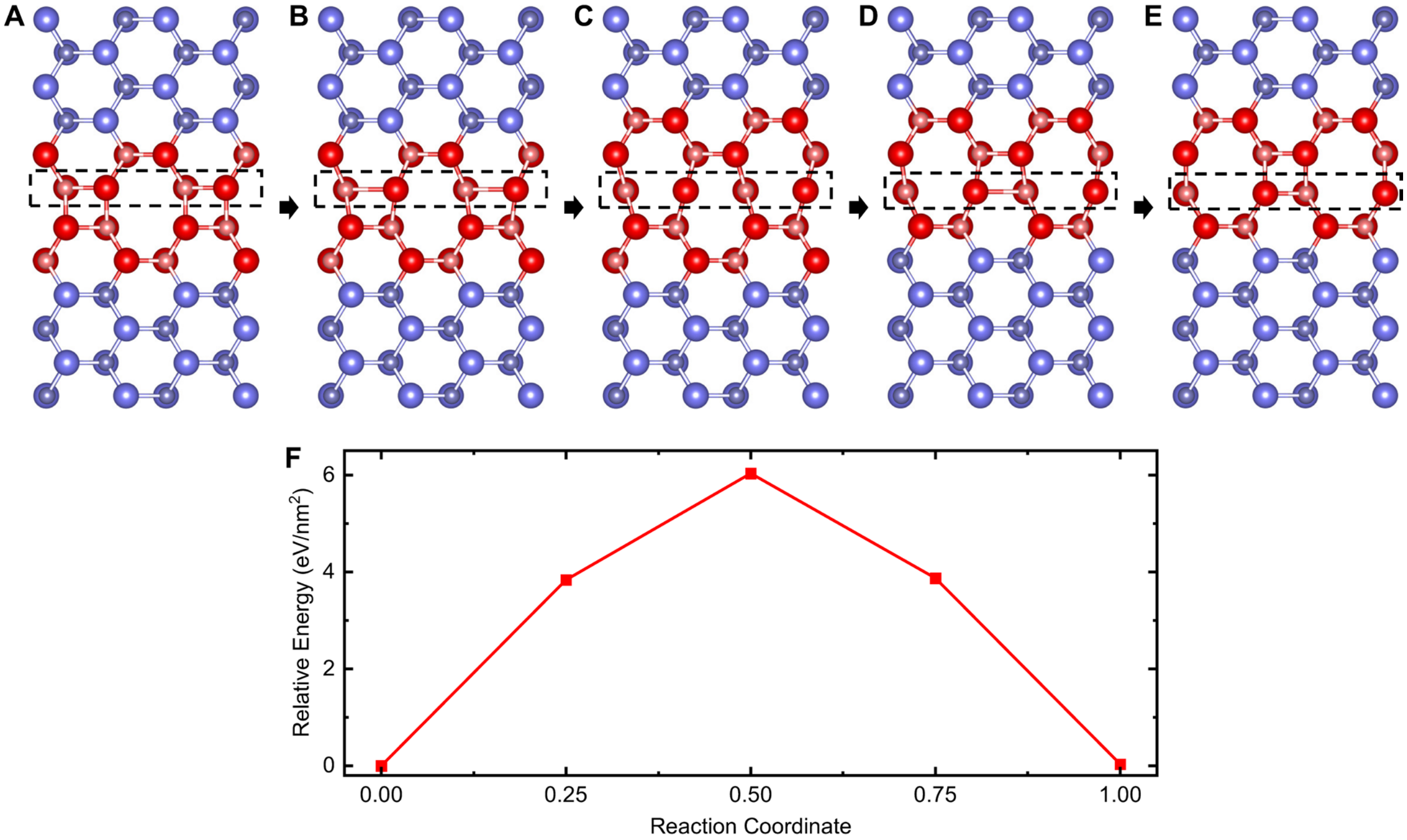

**Fig. S10. SF migration via atomic shuffling.**
For the initial SF (**A**), the atoms in the core layer undergo shuffling (**B** to **E**), ultimately resulting in a one-step migration of the dislocation in the $[\overline{1}\overline{1}20]$ direction (E). The migration barrier was simulated at an energy level of ~ 6.0 eV (**F**).

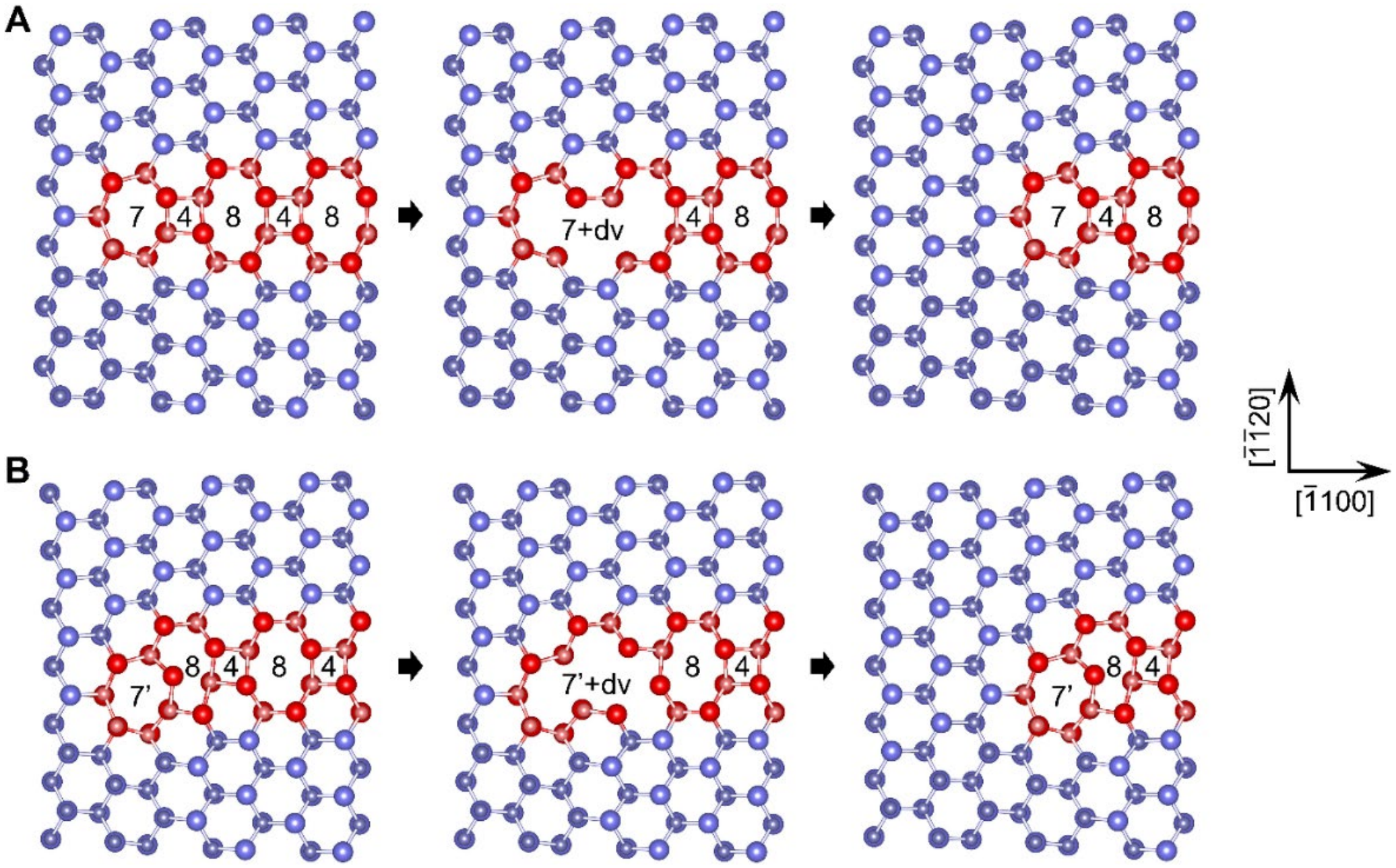

**Fig. S11. Double-vacancies absorption process of dissociation suppression.**

(**A**) An initial 7-atom-ring PD can be directly transformed into the next 7-atom-ring structure by absorbing two columns of vacancies. (**B**) An initial 7’-atom-ring PD can be directly transformed into the next 7’-atom-ring structure by absorbing two columns of vacancies.

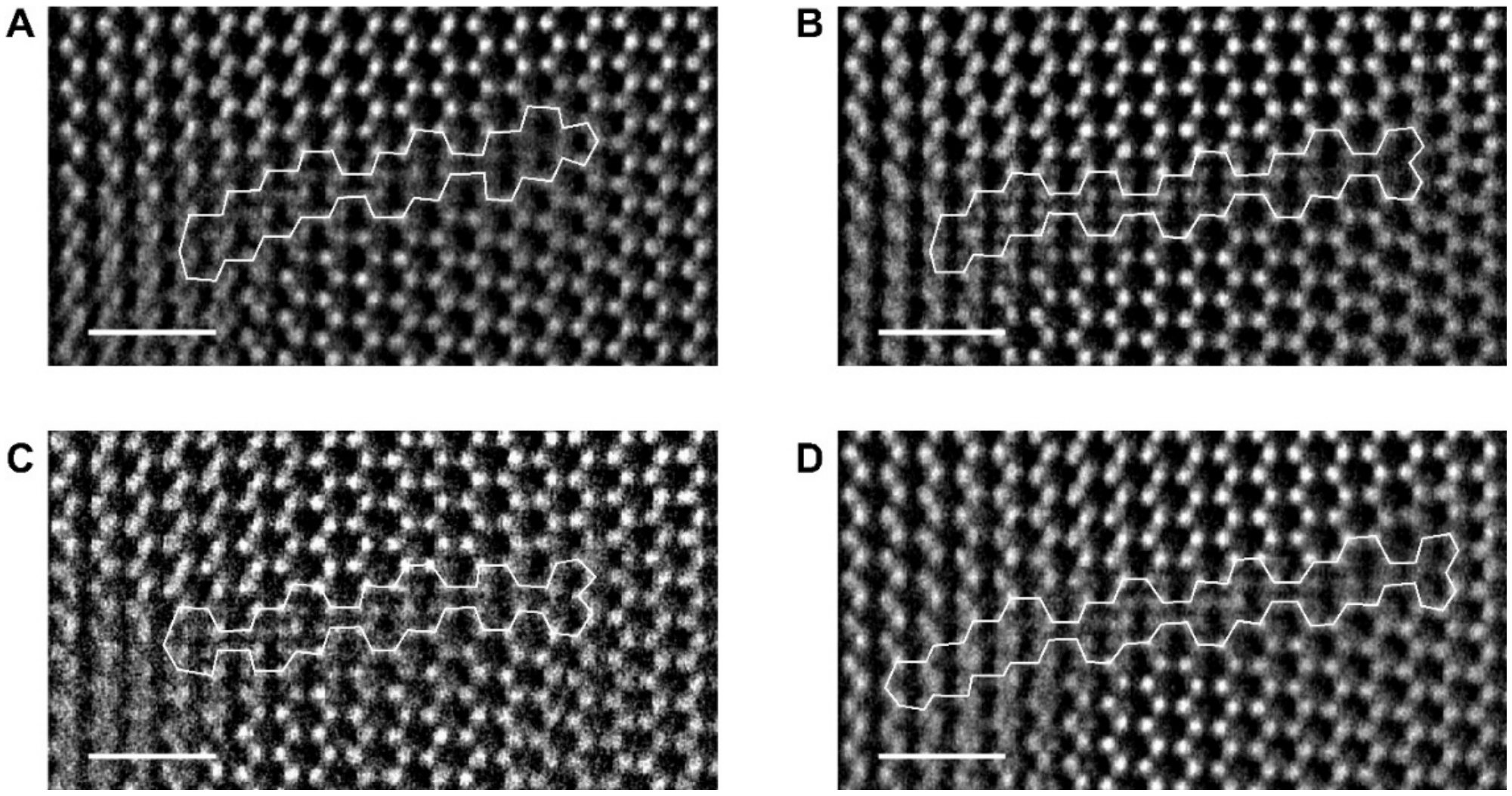

**Fig. S12. Other kinked dissociated structures through TKO.**
The orientations are (**A**) 16.4°, (**B**) 10.8°, (**C**) 7.1°, and (**D**) 12.9°, respectively. Scale bars: (A to D) 1 nm.

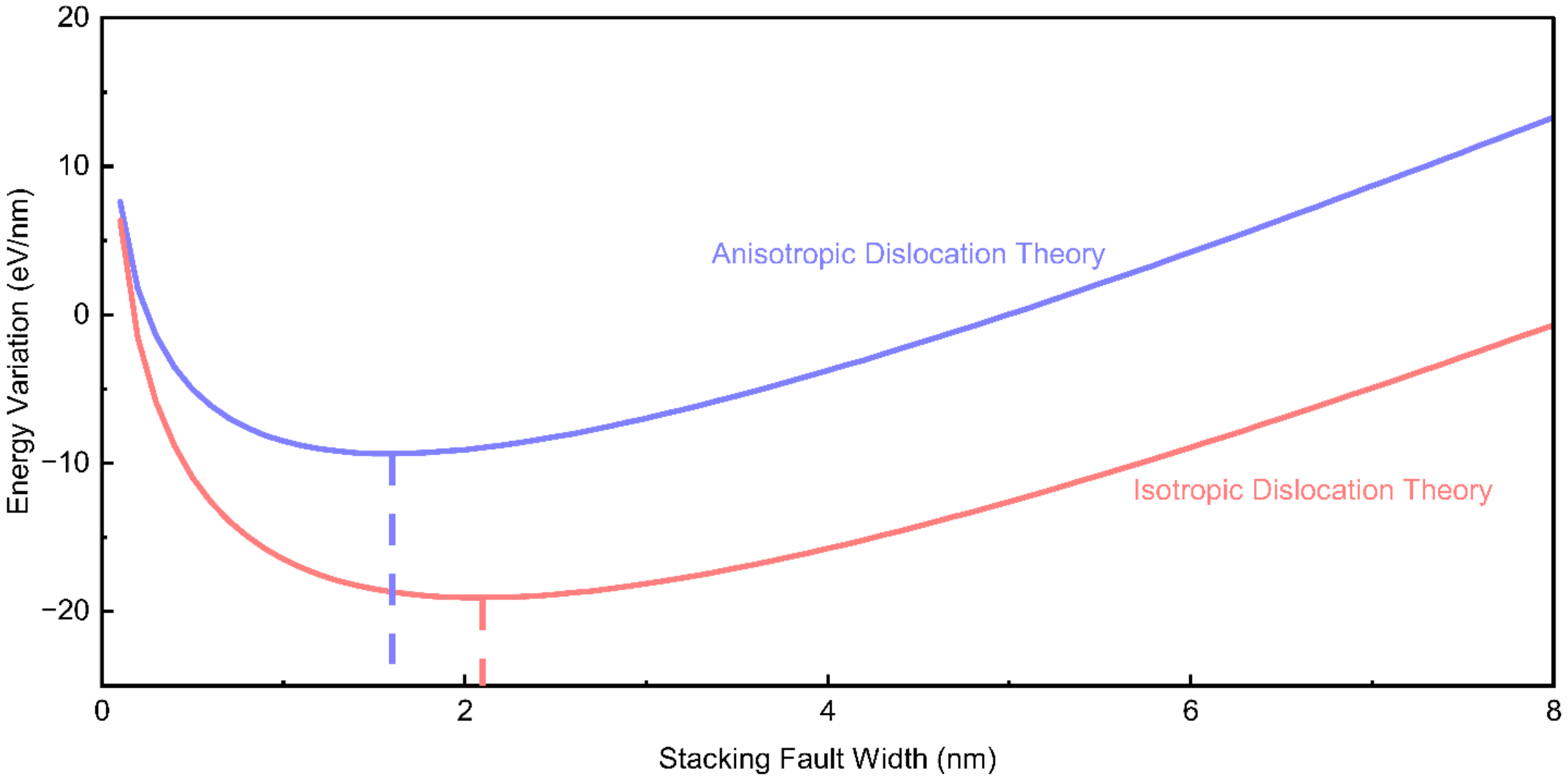

**Fig. S13. Relationship between the dislocation energy difference and the SF width.**
The two curves are based on the anisotropic and isotropic assumptions, respectively. The dislocation energy based on the anisotropic assumption yields stable positions that are closer to the experimental values. SFE takes the value of 5.89 $eV/nm^2$ obtained from the DFT calculation.

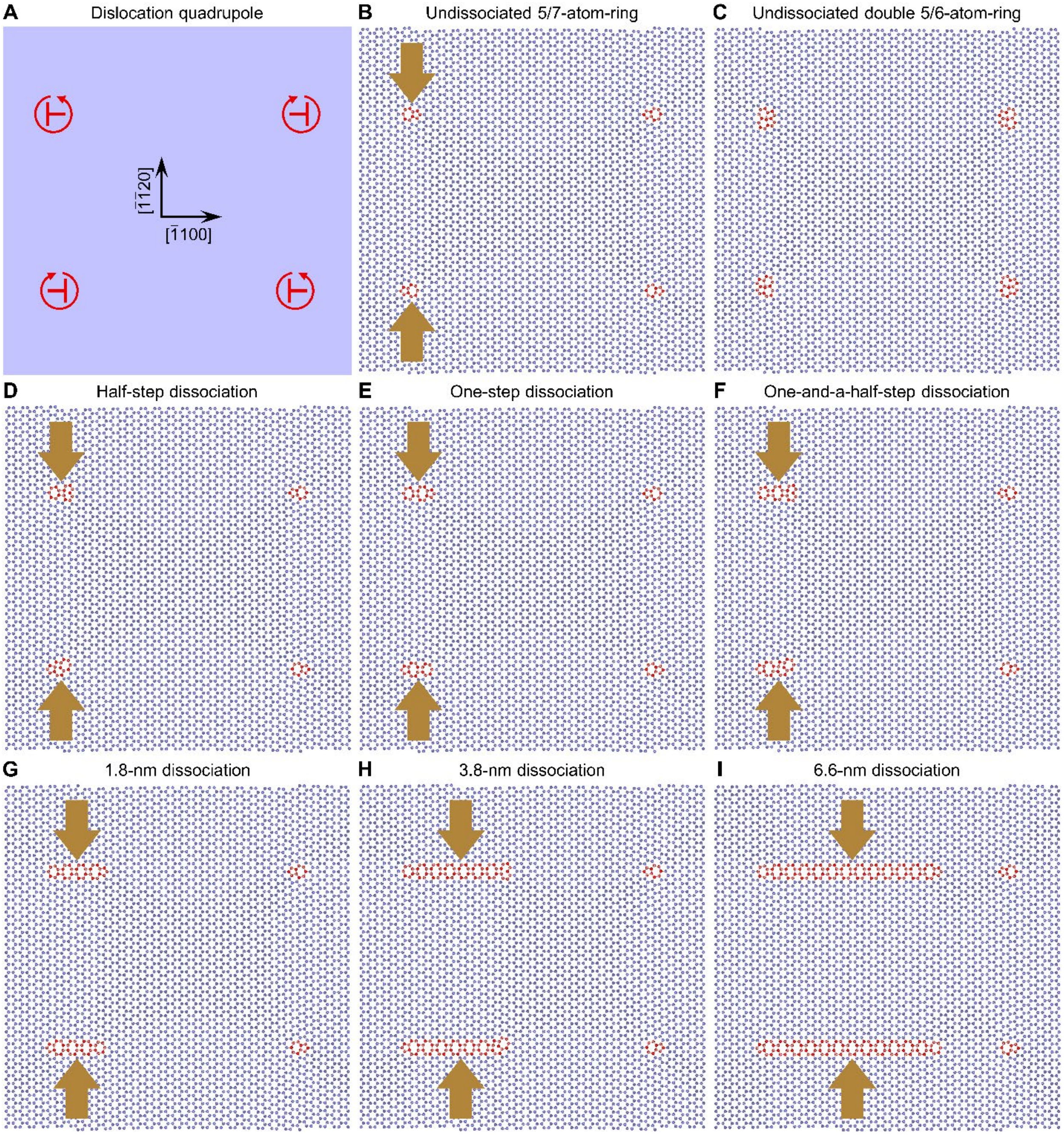

**Fig. S14. Construction of undissociated and dissociated dislocations.**

(**A**) A dislocation quadrupole is introduced in the supercell to satisfy the periodic boundary conditions. By setting different geometric centers for the dislocations, 5/7-atom-ring (**B**) and 8-atom-ring (**C**) structures can be obtained after relaxation. Next, for the two dislocations on the left, a vacancy column is introduced above and a interstitial column below, so as to maintain the total number of atoms in the supercell. Following relaxation, a structure with half-step dissociation is formed (**D**). Then, vacancy columns and interstitial columns are introduced in turn to form the one-step structure (**E**), the one-and-a-half-step structure (**F**), and all subsequent structures. Several typical structures are listed, correspond to dissociations of 1.8 nm (**G**), 3.8 nm (**H**), and 6.6 nm (**I**), respectively.

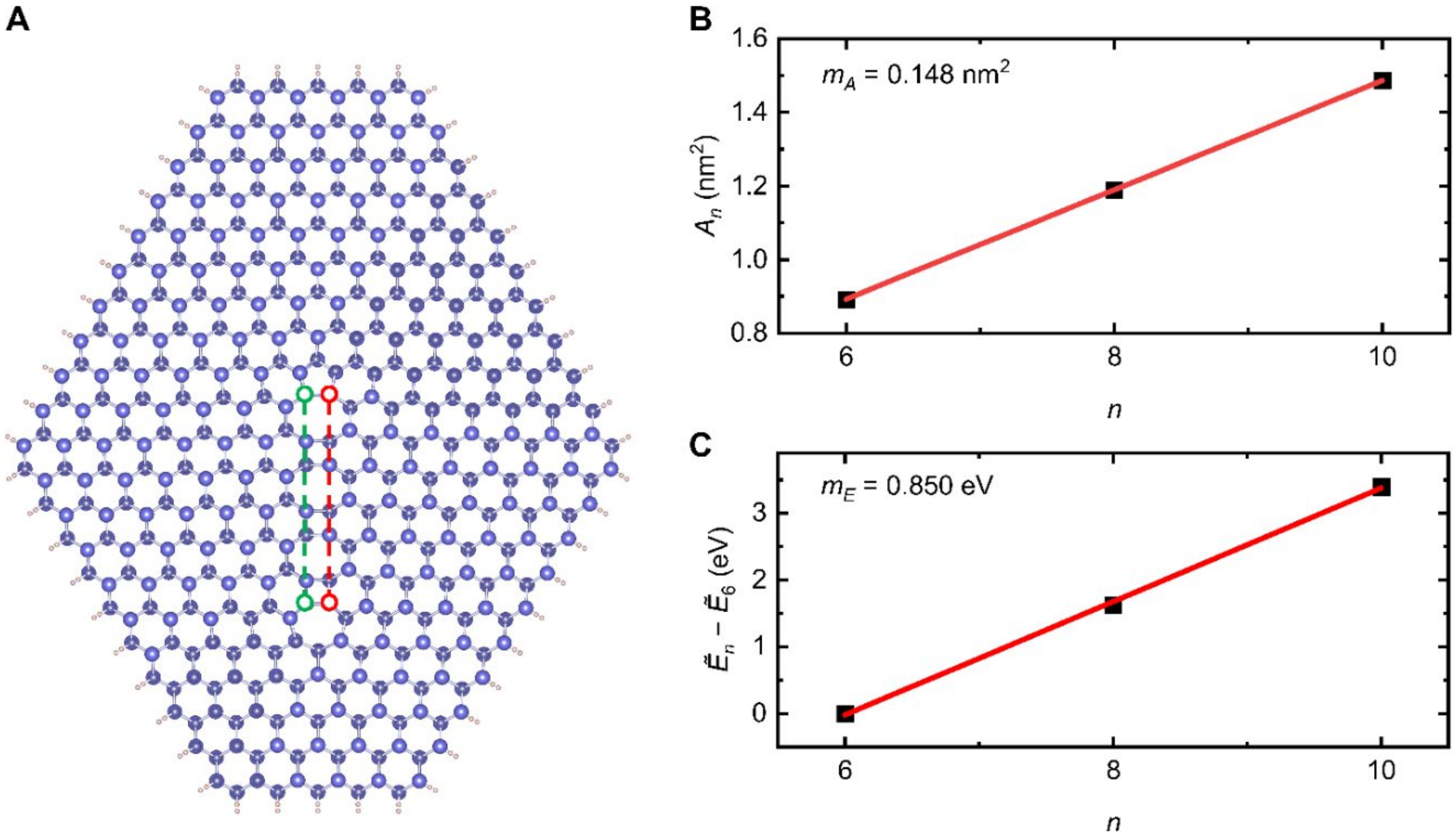

**Fig. S15. Estimation of the effective SF energy through supercell-cluster models.**

(**A**) Projection of the $n = 6$ cluster along the dislocation line. The green and red dashed lines mark the SF ribbon widths measured on the N and Ga sublattices, respectively. (**B**) Linear fit of the SF areas for $n = 6$, 8, and 10. Fitting the data yields $m_A = 0.148$ $nm^2$. (**C**) Linear fit of the composition-corrected energies relative to the $n = 6$ configuration. Fitting the data yields $m_E = 0.850$ eV. The ratio of the slopes in C and B gives an effective SFE of 5.73 eV $nm^{-2}$.

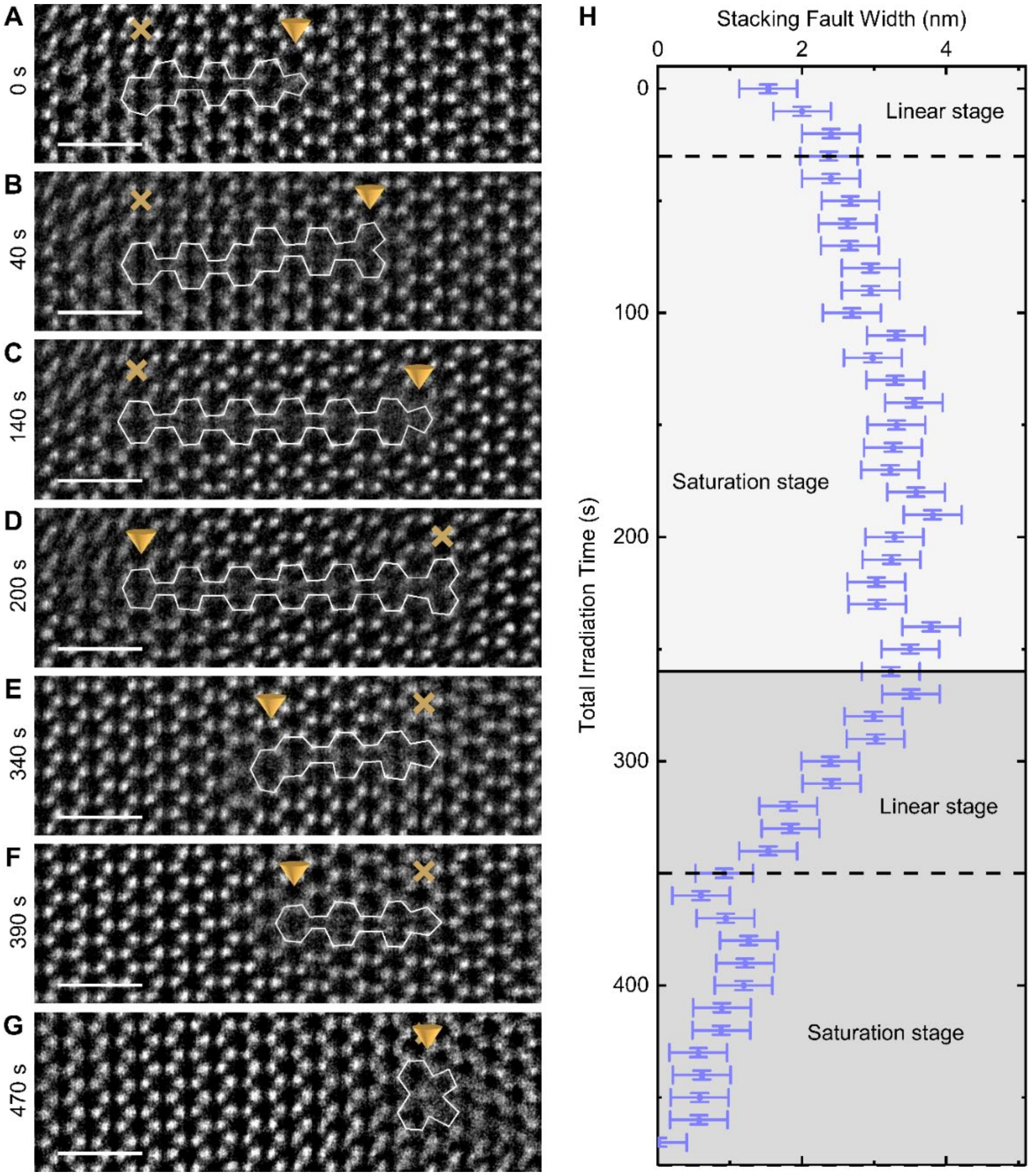

**Fig. S16. Evolution of the dislocation under 10 s step irradiation.**
(**A** to **G**) HAADF-STEM images series of a single mixed-type dislocation during targeted irradiation. At A to D, the FEB is focused at 5-atom-ring PD. At D to G, the FEB is focused at 7-atom-ring PD. (**H**) The relationship between SF width and irradiation time. Scale bar: (A to G) 1 nm.

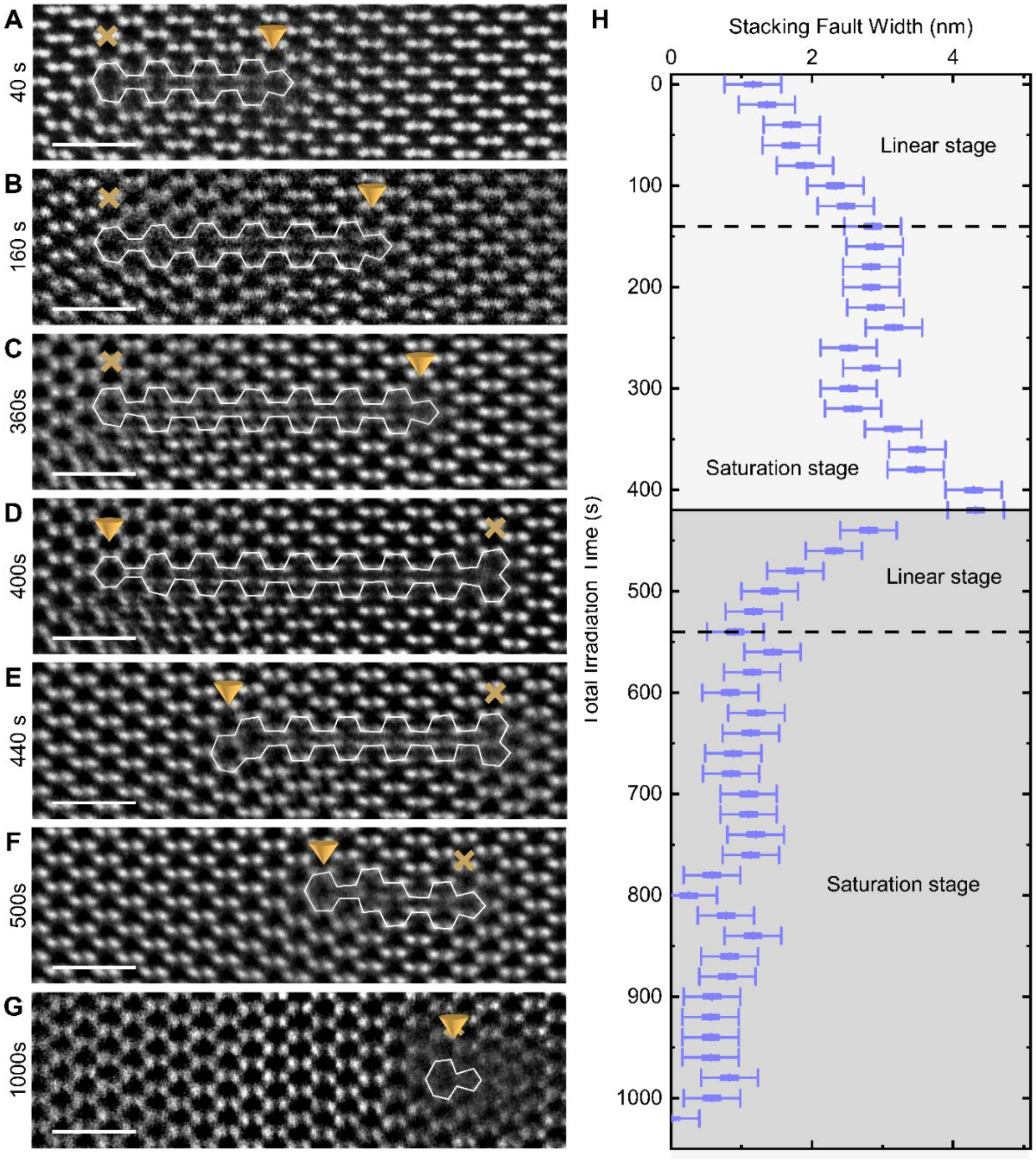

**Fig. S17. Evolution of the dislocation under 20 s step irradiation.**

(**A** to **G**) HAADF-STEM images series of a single mixed-type dislocation during targeted irradiation. At A to D, the FEB is focused at 5-atom-ring PD. At D to G, the FEB is focused at 7-atom-ring PD. (**H**) The relationship between SF width and irradiation time. Scale bar: (A to G) 1 nm.

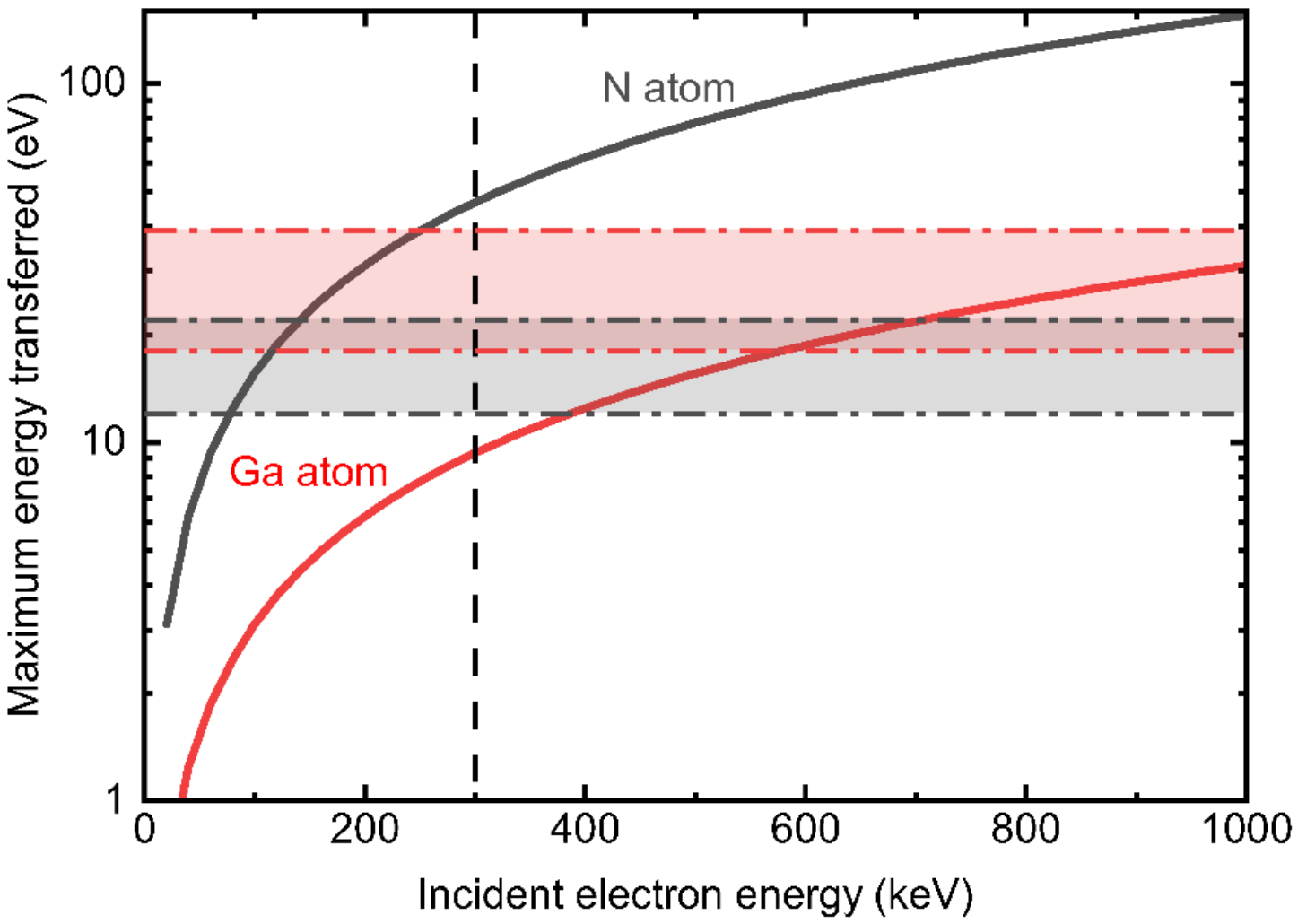

**Fig. S18. Maximum transfer energy of Ga and N atoms.**

The relationship between the maximum transfer energy of Ga and N atoms and the incident electron energy is shown. The figure also shows the displacement threshold energies required for Ga and N atoms. The red curve and shaded area represent Ga atoms, while the grey curve and shaded area represent N atoms. The displacement threshold energy was derived from references (*23–25*).

**Table S1. Key characteristic parameters for GaN.**
The values are taken from (*7*,*29*).

| Parameter | Symbol | Unit | Value |
| --- | --- | --- | --- |
| Lattce constant | $a$ | Å | 3.189 |
| | $c$ | Å | 5.185 |
| Young’s modulus | $Y$ | GPa | 150 |
| Poisson’s ratio | $\nu$ ($= C_{13}/(C_{11} + C_{12})$) | | 0.23 ± 0.06 |
| Elastic constants | $C_{11}$ | GPa | 374 |
| | $C_{12}$ | GPa | 106 |
| | $C_{13}$ | GPa | 70 |
| | $C_{33}$ | GPa | 379 |
| | $C_{44}$ | GPa | 101 |

**Table S2. SFE for the PSF in GaN.**

| SFE ($eV/nm^2$) | Method | Reference |
| --- | --- | --- |
| 5.89 | DFT cauculations employing the PBE exchange–correlation functional and PAW method | This work |
| 5.72 | Supercell-cluster models | This work |
| 5.2 | Energetic estimate | (*12*) |
| 7.2 | Plane-wave pseudopotential + local density approximation | (*19*) |
| 9.9 | Charge self-consistent density-functional based tight-binding | (*30*) |
| 7.9 | Plane-wave basis + supercell geometry + first-principles pseudopotentials | (*31*) |

**Movie S1.**

Tracking the expansion of the dissociated width of a dislocation through 30 s of FEB step irradiation.

**Movie S2.**

Tracking the suppression of the dissociated width of a dislocation through 30 s of FEB step irradiation.

**Movie S3.**

Tracking the expansion of the dissociated width of a dislocation through 10 s of FEB step irradiation.

**Movie S4.**

Tracking the suppression of the dissociated width of a dislocation through 10 s of FEB step irradiation.

**Movie S5.**

Tracking the expansion of the dissociated width of a dislocation through 20 s of FEB step irradiation.

**Movie S6.**

Tracking the suppression of the dissociated width of a dislocation through 20 s of FEB step irradiation.

# References and Notes

1. G. Kresse, J. Furthmüller, Efficient iterative schemes for ab initio total-energy calculations using a plane-wave basis set, *Phys. Rev. B* **54**, 11169–11186 (1996).
2. J. P. Perdew, K. Burke, M. Ernzerhof, Generalized gradient approximation made simple, *Phys. Rev. Lett.* **77**, 3865–3868 (1996).
3. G. Kresse, D. Joubert, From ultrasoft pseudopotentials to the projector augmented-wave method, *Phys. Rev. B* **59**, 1758–1775 (1999).
4. P. Hirel, Atomsk: A tool for manipulating and converting atomic data files, *Comput. Phys. Commun.* **197**, 212–219 (2015).
5. A. P. Thompson, H. M. Aktulga, R. Berger, D. S. Bolintineanu, W. M. Brown, P. S. Crozier, P. J. in 't Veld, A. Kohlmeyer, S. G. Moore, T. D. Nguyen, R. Shan, M. J. Stevens, J. Tranchida, C. Trott, S. J. Plimpton, LAMMPS—a flexible simulation tool for particle-based materials modeling at the atomic, meso, and continuum scales, *Comput. Phys. Commun.* **271**, 108171 (2022).
6. A. Béré, A. Serra, On the atomic structures, mobility and interactions of extended defects in GaN: Dislocations, tilt and twin boundaries, *Philos. Mag.* **86**, 2159–2192 (2006).
7. H. Morkoç, *Handbook of Nitride Semiconductors and Devices, Vol. 1: Materials Properties, Physics and Growth* (Wiley-VCH, New York, 2008).
8. I. Belabbas, A. Béré, J. Chen, S. Petit, M. Akli Belkhir, P. Ruterana, G. Nouet, Atomistic modeling of the $(a+c)$-mixed dislocation core in wurtzite GaN, *Phys. Rev. B* **75**, 115201 (2007).
9. I. Belabbas, J. Chen, G. Nouet, Electronic structure and metallization effects at threading dislocation cores in GaN, *Comput. Mater. Sci.* **90**, 71–81 (2014).
10. H. Xiong, J. Wu, Z. Fang, Atomic-scale studies of $(a+c)$-type dislocation dissociation in wurtzite GaN, *Appl. Phys. Express* **11**, 025502 (2018).
11. H. Yang, J. G. Lozano, T. J. Pennycook, L. Jones, P. B. Hirsch, P. D. Nellist, Imaging screw dislocations at atomic resolution by aberration-corrected electron optical sectioning, *Nat. Commun.* **6**, 7266 (2015).
12. P. B. Hirsch, J. G. Lozano, S. Rhode, M. K. Horton, M. A. Moram, S. Zhang, M. J. Kappers, C. J. Humphreys, A. Yasuhara, E. Okunishi, P. D. Nellist, The dissociation of the $[a+c]$ dislocation in GaN, *Philos. Mag.* **93**, 3925–3938 (2013).
13. S. Fan, R. Liu, Y. Huang, J. Liu, X. Zhan, X. Sun, M. Feng, Y. Yin, Q. Sun, H. Yang, Observation of threading dislocations and misfit dislocation half-loops in GaN/AlGaN heterostructures grown on Si using electron channeling contrast imaging, *J. Appl. Phys.* **132**, 105302 (2022).
14. M. A. Moram, C. S. Ghedia, D. V. S. Rao, J. S. Barnard, Y. Zhang, M. J. Kappers, C. J. Humphreys, On the origin of threading dislocations in GaN films, *J. Appl. Phys.* **106**, 073513 (2009).
15. D. B. Williams, C. B. Carter, *Transmission Electron Microscopy: A Textbook for Materials Science* (Springer, New York, 2009).

16. J. Ghatak, A. Chatterjee, S. M. Shivaprasad, Site-specific angular dependent determination of inelastic mean free path of 300 keV electrons in GaN nanorods, *J. Microsc.* **282**, 250–257 (2021).

17. E. Müller, M. Hugenschmidt, D. Gerthsen, Electron-beam broadening in electron microscopy by solving the electron transport equation, *Phys. Rev. Res.* **2**, 043313 (2020).

18. C. M. Drum, Intersecting faults on basal and prismatic planes in aluminium nitride, *Philos. Mag.* **11**, 313–334 (1965).

19. J. E. Northrup, Theory of the $(1\underline{2}10)$ prismatic stacking fault in GaN, *Appl. Phys. Lett.* **72**, 2316–2318 (1998).

20. P. M. Anderson, J. P. Hirth, J. Lothe, *Theory of Dislocations*, 3rd ed. (Cambridge Univ. Press, New York, 2017).

21. K. Shiraishi, A new slab model approach for electronic structure calculation of polar semiconductor surface, *J. Phys. Soc. Jpn.* **59**, 3455–3458 (1990).

22. R. F. Egerton, P. Li, M. Malac, Radiation damage in the TEM and SEM, *Micron* **35**, 399–409 (2004)

23. J. Nord, K. Nordlund, J. Keinonen, Molecular dynamics study of damage accumulation in GaN during ion beam irradiation, *Phys. Rev. B* **68**, 184104 (2003).

24. H. Y. Xiao, F. Gao, X. T. Zu, W. J. Weber, Threshold displacement energy in GaN: Ab initio molecular dynamics study, *J. Appl. Phys.* **105**, 123527 (2009).

25. A. S. Hauck, M. Jin, B. R. Tuttle, Atomic displacement threshold energies and defect generation in GaN, AlN, and AlGaN: A high-throughput molecular dynamics investigation, *Appl. Phys. Lett.* **124**, 152107 (2024).

26. V. Leitgeb, L. Mitterhuber, B. Kosednar-Legenstein, E. Bahat-Treidel, F. Brunner, E. Kraker, Thermal properties of GaN layers on foreign vs native substrates: Enabling cost-effective solutions for vertical GaN-based transistors, *J. Appl. Phys.* **138**, 075104 (2025).

27. W. A. McKinley, H. Feshbach, The Coulomb scattering of relativistic electrons by nuclei, *Phys. Rev.* **74**, 1759 (1948).

28. R. F. Egerton, R. McLeod, F. Wang, M. Malac, Basic questions related to electron-induced sputtering in the TEM, *Ultramicroscopy* **110**, 991–997 (2010).

29. Y. Takagi, M. Ahart, T. Azuhata, T. Sota, K. Suzuki, S. Nakamura, Brillouin scattering study in the GaN epitaxial layer, *Physica B* **219–220**, 547–549 (1996).

30. J. Elsner, M. Kaukonen, M. I. Heggie, M. Haugk, Th. Frauenheim, R. Jones, Domain boundaries on $\{11\overline{2}0\}$ planes in GaN: A theoretical study, *Phys. Rev. B* **58**, 15347–15350 (1998).

31. J. E. Northrup, Shallow electronic states induced by prismatic stacking faults in AlN and GaN, *Appl. Phys. Lett.* **86**, 071901 (2005).